\documentclass[aip,jcp,reprint,citeautoscript,floatfix,longbibliography]{revtex4-1}
\usepackage{natbib}
\usepackage{graphicx}
\usepackage[caption=false,lofdepth,lotdepth]{subfig}
\usepackage{import}
\usepackage{lmodern}
\usepackage[colorinlistoftodos,color=black!30]{todonotes}
\usepackage{amsmath, amsthm, amssymb, mathtools}
\usepackage[T1]{fontenc}
\usepackage{microtype}
\usepackage[utf8]{inputenc}
\usepackage{url}
\usepackage{enumerate}
\usepackage{physics} %
\usepackage{bm} %
\usepackage{booktabs,tabularx}

\usepackage[hidelinks]{hyperref} %
\usepackage{cleveref} %
\usepackage{accents}
\usepackage{layouts}
\usepackage{booktabs}
\usepackage{float}

\crefname{equation}{Eq.}{Eqs.}
\crefname{section}{Sec.}{Secs.}
\crefname{table}{Tab.}{Tabs.}
\crefname{figure}{Fig.}{Figs.}
\crefname{subfigure}{Fig.}{Figs.}

\usepackage[nolist,nohyperlinks]{acronym}

\usepackage{pgfplots}
\usetikzlibrary{pgfplots.groupplots}

\pgfplotsset{compat=1.5}

\usepackage{siunitx} %
\usepackage{multirow} %
\usepackage{bbm}

\expandafter\gdef\csname r@SI:fig:detailed_infinit\endcsname{{S1}{S4}{}{}{}}
\expandafter\gdef\csname r@SI:fig:irepflow\endcsname{{S3}{S6}{}{}{}}
\expandafter\gdef\csname r@SI:fig:shawf\endcsname{{S2}{S5}{}{}{}}
\expandafter\gdef\csname r@SI:sec:cellulose\endcsname{{II\,L}{S35}{}{}{}}
\expandafter\gdef\csname r@SI:sec:cffe\endcsname{{II\,C}{S16}{}{}{}}
\expandafter\gdef\csname r@SI:sec:diels-alder\endcsname{{II\,J}{S32}{}{}{}}
\expandafter\gdef\csname r@SI:sec:dna\endcsname{{II\,F}{S22}{}{}{}}
\expandafter\gdef\csname r@SI:sec:h2o\endcsname{{II\,D}{S18}{}{}{}}
\expandafter\gdef\csname r@SI:sec:mlp\endcsname{{II\,M}{S37}{}{}{}}
\expandafter\gdef\csname r@SI:sec:mper\endcsname{{II\,A}{S11}{}{}{}}
\expandafter\gdef\csname r@SI:sec:nacl\endcsname{{II\,K}{S34}{}{}{}}
\expandafter\gdef\csname r@SI:sec:protein-folding\endcsname{{II\,E}{S20}{}{}{}}
\expandafter\gdef\csname r@SI:sec:t4l_benzene\endcsname{{II\,I}{S30}{}{}{}}

\graphicspath{{figures/}}

\begin{document}

\definecolor{plt_blue}{RGB}{31,119,180}
\definecolor{plt_orange}{RGB}{255,127,14}
\definecolor{plt_green}{RGB}{44,160,44}
\definecolor{plt_red}{RGB}{214,39,40}

\title{
  Making rare events routine observations in molecular dynamics
}
\author{Lukas Baldauf}
\affiliation{Norwegian University of Science and Technology, Department of Chemistry and Biomedical Science,
NO-7491 Trondheim, Norway}
\author{Massimo Bocus}
\affiliation{Center for Molecular Modeling, Ghent University, Technologiepark 46, 9052 Zwijnaarde, Belgium}
\author{An Ghysels}
\affiliation{IBiTech - BioMMedA group, Ghent University, Corneel Heymanslaan 10, entrance 97, 9000 Gent, Belgium}
\author{Anders Lervik}
\affiliation{Norwegian University of Science and Technology, Department of Chemistry and Biomedical Science,
NO-7491 Trondheim, Norway}
\author{Simen Ziel Michler}
\affiliation{Norwegian University of Science and Technology, Department of Chemistry and Biomedical Science,
NO-7491 Trondheim, Norway}
\author{Sina Safaei}
\affiliation{IBiTech - BioMMedA group, Ghent University, Corneel Heymanslaan 10, entrance 97, 9000 Gent, Belgium}
\author{Wataru Shinoda}
\affiliation{Research Institute for Interdisciplinary Science, Okayama University, Okayama 700-8530,
Japan}
\author{Titus S. van Erp}
\email{titus.van.erp@ntnu.no}
\affiliation{Norwegian University of Science and Technology, Department of Chemistry and Biomedical Science,
NO-7491 Trondheim, Norway}
\author{Stan A.T. van Kraaij}
\affiliation{Computational Chemistry, Van 't Hoff Institute for Molecular Sciences, University of Amsterdam, Amsterdam, The Netherlands}
\author{Jocelyne Vreede}
\affiliation{Computational Chemistry, Van 't Hoff Institute for Molecular Sciences, University of Amsterdam, Amsterdam, The Netherlands}
\author{Elias Wils}
\affiliation{IBiTech - BioMMedA group, Ghent University, Corneel Heymanslaan 10, entrance 97, 9000 Gent, Belgium}
\author{Daniel T. Zhang}
\email{daniel.t.zhang@ntnu.no}
\affiliation{Norwegian University of Science and Technology, Department of Chemistry and Biomedical Science,
NO-7491 Trondheim, Norway}
\affiliation{Research Institute for Interdisciplinary Science, Okayama University, Okayama 700-8530,
Japan}

\begin{abstract}
Direct simulation of chemical reactions, biomolecular rearrangements, and phase transitions yields mechanistic insight in atomic detail, yet long waiting times often place these events beyond the reach of conventional molecular dynamics. While extensive efforts to bypass this rare event problem have been made, current approaches typically require substantial prior knowledge or investigation, such as applying external bias along well-defined reaction coordinates or constructing artificial starting configurations close to the transition state.
As a consequence, efficiently observing complete, unbiased rare events remains a practical challenge.
Here we show that rare events can be quickly and directly sampled starting from a single equilibrated geometry,
without requiring the use of biasing forces, a perfect reaction coordinate, or knowledge of the end state.
This is achieved with Infinit,
an adaptive path sampling method that automatically samples progressively rarer trajectories through a series of short path sampling simulations.
Across coarse-grained, atomistic, and quantum-mechanical simulations of chemical reactions, crystal nucleation, soft-matter, and biomolecular processes, most applications yield a complete transition within one or two days of simulation on a single compute node.
Together, these applications demonstrate that rare events can become routine observations without significant prior knowledge, enabling subsequent characterization and accelerated mechanistic discovery.
\end{abstract}

\maketitle

\noindent
Whether investigating chemical reactions, protein folding, nucleation, or other phenomena of interest with 
molecular dynamics
(MD) simulations, the ubiquitous rare event sampling problem invariably arises: observing even a single barrier-crossing event may require prohibitively long waiting times, as MD simulations usually tend toward and spend most of their time propagating within local metastable states. 
For example, independent of the system scale or level of theory, the time spent in an initial stable state $A$ (reactant, unfolded, liquid phase, etc.) typically vastly exceeds the time needed to traverse the pathway connecting $A$ with a different stable state $B$ (product, folded, solid phase, etc.). 
This inability to observe $A{\rightarrow}B$ pathways within the timescales accessible to conventional MD (CMD) simulations leaves the mechanistic picture of rare event processes incomplete.

One class of enhanced sampling methods addresses this issue by applying a biasing potential to the underlying dynamics. Prominent methods like umbrella sampling (US)~\cite{torrie_nonphysical_1977} or metadynamics~\cite{laio_escaping_2002} restrain or push the system along predefined collective variables (CVs) that approximate the true reaction coordinate. %
While enabling accelerated sampling, these methods inherently distort the underlying dynamics and primarily limit mechanistic insight to low-dimensional free energy projections that critically depend on the choice of the defined CVs\cite{van_erp_generalized_2026}.

Alternatively, building on transition path sampling\cite{bolhuis_transition_2002}, transition interface sampling (TIS)~\cite{van_erp_novel_2003} offers a bias-free, Monte-Carlo (MC)-based solution by defining nonintersecting interfaces $\lambda_0<\lambda_1<\dots<\lambda_n$ where $\lambda_0=\lambda_A$ and $\lambda_n=\lambda_B$, and $\lambda(x)$ is the order parameter characterizing the transition progress. Their associated path ensembles $[i^+]$ for $i=0, \dots, n-1$ sample $A{\rightarrow}A/B$ paths ($A{\rightarrow}A$ or $A{\rightarrow}B$) of increasing rarity \cite{van_erp_novel_2003, van_erp_elaborating_2005}.
Paths are typically generated via MC moves like \textit{shooting}, 
which select a configuration $x$ from a previously sampled path and initiate MD trajectories by propagating the system both forward and backward in time,
usually with velocities redrawn from the Maxwell-Boltzmann distribution \cite{dellago_transition_1998,bolhuis_transition_2002}.
In doing so, TIS leverages the natural dynamics of the system to reveal pathways connecting $A$ and $B$, defined by $\lambda(x)<\lambda_A$ and $\lambda(x)>\lambda_B$.
To improve convergence, TIS has since been extended with highly decorrelating shooting moves such as high-acceptance wire-fencing (WF) \cite{zhang_enhanced_2023,michler2026multi}, the zero-minus ensemble $[0^-]$ exploring the interior of state $A$ $(\lambda(x)<\lambda_A)$ \cite{van_erp_reaction_2007}, and parallel,
asynchronous, and infinite-swap
replica exchange ($\infty$RETIS) \cite{roet_exchanging_2022,zhang_highly_2024,safaei_ghysels_hretis_2026}.

A general challenge hindering the application of enhanced sampling methods is the absence of pre-observed, unbiased $A{\rightarrow}B$ events.
Without direct insight into the mechanistic pathway, biased methods must typically presuppose a reaction coordinate that may not always completely align with how the true transition proceeds 
\cite{bocus_dynamically_2026, zhang_membrane_2026}.
$\infty$RETIS, in comparison, depends on rare geometries to seed the initial generation of statistically rare paths.
However, $\infty$RETIS provides no means to generate these initial geometries and has traditionally relied on biased simulations \cite{ basner_how_2005} or pre-generated artificial geometries \cite{hantal_nucleation_2026}, and must consequently spend shooting moves to decorrelate the initial bias \cite{hall_practical_2022}.

$\infty$RETIS carries another initialization complication: the optimal interface placements $\lambda_i$ are not known a priori and are typically guessed initially and then optimized through successive $\infty$RETIS simulations.
This initialization problem can, however, be turned into its own solution, which we call \textit{Infinit}.
Starting from nothing more than an equilibrated configuration in state $A$, Infinit repeatedly launches short $\infty$RETIS simulations that automatically optimize the interface positions $\lambda_i$ while enabling efficient generation of rare and unbiased $A{\rightarrow}A/B$ trajectories.
Early versions of this approach have already enabled studies of membrane permeation, pore formation, and heterogeneous catalysis \cite{safaei_exact_2025,zhang_membrane_2026,bocus_dynamically_2026, kadowaki_structure-dependent_2026,sidler_organisation_2026}.
Here Infinit is presented as a general discovery tool, and its performance is demonstrated on 20 processes spanning chemistry, biophysics, and materials science.

\begin{figure*}[t]
    \centering
    \includegraphics[width=\linewidth]{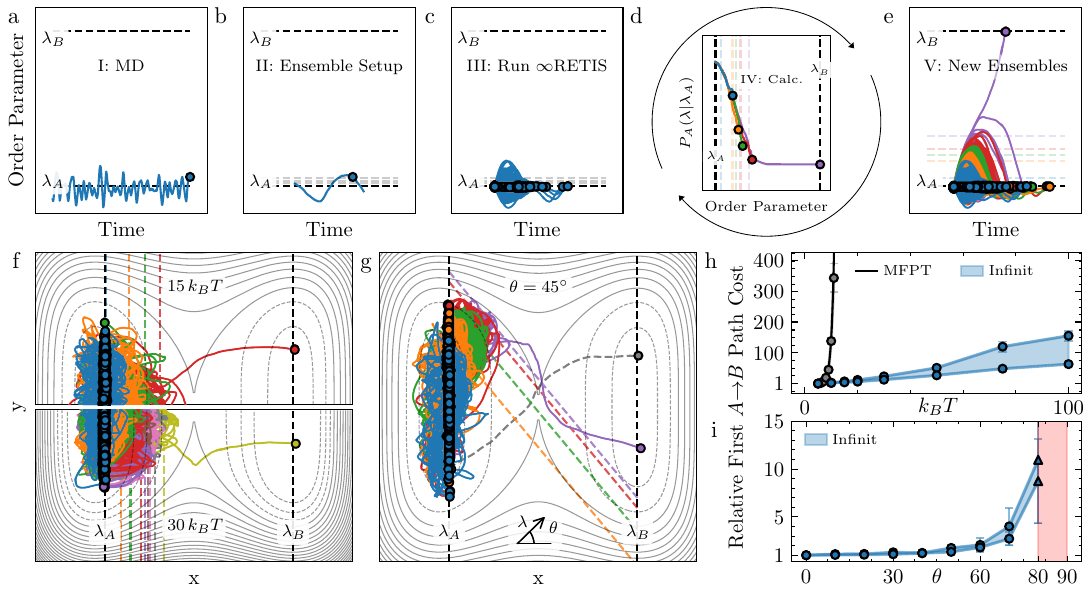}
    \caption{
    (a-e)
    The Infinit procedure.
    (f-g) Infinit on the 2D double-well potential.
    Colors indicate each path's epoch of creation, while points indicate the path's starting and ending points.
    The colored, dashed interfaces indicate the highest, non-terminal $\lambda_{n-1}$ interface at each epoch; see also Fig.~\ref*{SI:fig:detailed_infinit}.
    (f) Two Infinit simulations on a 2D potential sampling across the optimal coordinate $x$. Two subfigures are stacked on top of each other. The upper half corresponds to a barrier height of 15 $k_BT$, and the lower to 30 $k_BT$, measured from the local minimum to the transition state.
    (g) A non-optimal order parameter example crossing the 15 $k_BT$ barrier with the purple epoch sampling the first $A{\rightarrow}B$ path.
    The dashed gray curve displays the last sampled $A{\rightarrow}B$ path after a follow-up epoch of 2000 MC moves, showing how Infinit also enables path relaxation. 
    (h-i) The total number of MD steps, relative to the number of MD steps in a simulation with a barrier of height 5 $k_BT$, for generating the first reactive path from $\lambda_A$ to $\lambda_B$ vs (h) barrier height (units $k_BT$) and (i) order parameter orthogonality. The upper and lower Infinit region limits in (h-i) display the cost when running $\infty$RETIS with uniform or scaled ensemble selection probabilities for its shooting moves (Infinit$_0$ and Infinit$_2$, see Appendix \ref{methods:enss}). %
    The last data point in (i) at $\theta=80^\circ$ shows the average cost of the successful Infinit trials.
    The MFPT error bars are standard error estimates using block error analysis \cite{vervust_pyretis_2024}, while the Infinit error bars are the standard deviation of 20 Infinit trials per point.
    }
    \label{fig:combo}
\end{figure*}

\section{Overview of Infinit}
\noindent
$\infty$RETIS can in principle be initiated directly from an MD simulation exploring state $A$ (Fig.~\ref{fig:combo}a).
Assuming $\lambda_{\text{max}}$ is the largest $\lambda(x)$ value observed in a trajectory thus far, valid paths for path ensembles $[0^-]$ and  $[i^+]$ whose interface $\lambda_i < \lambda_{\text{max}}$ (Fig.~\ref{fig:combo}b) can be extracted.
New paths can then be generated with $\infty$RETIS (Fig.~\ref{fig:combo}c).
By construction, the [$i^+$] path ensembles only accept paths crossing %
$\lambda_i>\lambda_A$,
thereby enhancing the sampling of paths that are rare in CMD, and even more so with increasing $\lambda_i$.
The core idea of Infinit is to iteratively exploit this approach to define new ensembles sampling paths with progressively greater $\lambda_{\text{max}}$ values until a termination criterion is met, such as sampling an $A{\rightarrow}B$ path.

Automating this process requires systematic determination of the number and location of the interfaces $\lambda_i$, 
for which the crossing probability $P_A(\lambda|\lambda_0)$ provides a natural basis.
Calculated by any TIS-based method, $P_A(\lambda|\lambda_0)$ is the probability of a path leaving $\lambda_0$ to cross $\lambda$ before returning to $\lambda_0$.
Given $\lambda_0$, the first guess of $\lambda_1$ can be defined by fulfilling a user-set local crossing probability $P_L$, which is typically set to 0.3 \cite{cabriolu_foundations_2017}. For instance, setting $P_A(\lambda_{1}|\lambda_0)\approx P_L=0.3$ means that about 3 out of 10 paths in $[0^+]$ also cross $\lambda_1$.
Subsequent interfaces $\lambda_{i+1}$ follow recursively through the same criterion $P_A(\lambda_{i+1}|\lambda_i)\approx P_L$. 
Additional interfaces are added until $\lambda_\mathrm{max}$ is reached, which is the maximum $\lambda(x)$ value observed over all sampled paths so far.
For $\infty$RETIS, however, $N_w$ workers run shooting moves in parallel, and the number of interfaces is set to $n=2N_w$.
This typically yields higher local crossing probabilities than 0.3, letting
$P_A(\lambda_{i+1}|\lambda_i)$ be determined from
\begin{equation}
\label{eq:pcross_intf0}
  P_A(\lambda_{i+1}|\lambda_i)^n = P_A(\lambda_{\text{max}}|\lambda_0)
\end{equation}
Infinit is illustrated in Fig.~\ref{fig:combo}a--e (and in Fig.~\ref*{SI:fig:detailed_infinit}), and proceeds as follows:

\begin{enumerate}
    \item[I] Given a CMD trajectory, propose an order parameter $\lambda(x)$ and the two terminal interfaces $\lambda_A$, $\lambda_B$.
    If unknown, $\lambda_B$ may be set arbitrarily large, 
    but the actual arrival to $B$ should then be monitored.
    \item[II]
    Equally spaced intermediate interfaces $\lambda_1 < \dots < \lambda_{N_w-1}$ between $\lambda_A$ and $\lambda_{\text{max}}$ are defined, allowing $N_w$ shooting moves to be performed in parallel.

    \item[III] Run a short $\infty$RETIS simulation.
    \item[IV] Calculate or update $P_A(\lambda|\lambda_0)$.
    Update $\lambda_\text{max}$.
    \item[V] Given $n$ and $P_A(\lambda|\lambda_0)$, place interfaces $\lambda_i$ and populate their corresponding path ensembles, prioritizing the most recent replicas.
    This is done by placing $\lambda_i$ according to $P_A(\lambda_{i+1}|\lambda_i)$ in Eq.~\ref{eq:pcross_intf0}.
    If $P_A(\lambda_{i+1}|\lambda_i)<P_L$, the number of path ensembles $n$ can be increased by setting $P_A(\lambda_{i+1}|\lambda_i)\approx P_L$.
\end{enumerate}
Successive iterations of steps III-V, referred to as Infinit ``epochs'', will steadily define path ensembles sampling increasingly rare paths until $A{\rightarrow}B$ paths are generated if the proposed order parameter $\lambda(x)$ adequately captures the reaction pathway.
Once the first $A{\rightarrow}B$ path is generated, $\lambda_\mathrm{max} >\lambda_B$ is obtained. The last path ensemble is then placed such that $A{\rightarrow}B$ paths are sampled approximately 3 out of 10 times when $P_A(\lambda_n|\lambda_{n-1}) \approx 0.3$.

  The description is here deliberately kept brief enough to explain how sequential $\infty$RETIS simulations can be run autonomously from state $A$ to the start of a production $\infty$RETIS simulation. A detailed sketch of steps I--V in the current implementation is shown in Fig.~\ref*{SI:fig:detailed_infinit}. $\infty$RETIS and Infinit are implemented in the \texttt{infretis} and \texttt{inftools} Python packages available on GitHub \cite{infretis2026software}.

\subsection{Illustrative example: a 2D potential}
\noindent
We benchmark Infinit on a 2D double-well potential model
where the simulation cost required to generate an $A{\rightarrow}B$ event with CMD and Infinit is considered  (Fig.~\ref{fig:combo}f-i and Appendix \ref{sec:infbh}). The cost is measured as the total number of MD steps used to create an $A{\rightarrow}B$ path, starting from an initial configuration at $\lambda_A$. For a CMD simulation, this cost is the mean first passage time (MFPT), calculated from the inverse rate of an $\infty$RETIS simulation to avoid extremely long waiting times. The MFPT increases \textit{exponentially} with barrier height, while the number of MD steps required by Infinit to sample an $A{\rightarrow}B$ event increased approximately \textit{linearly} over the range tested (Fig.~\ref{fig:combo}f, h). This reduced cost arises because successive epochs encourage sampling progressively rarer path ensembles higher in the barrier region, rather than letting the MD spend all its time around the state $A$ basin of attraction. Additionally, using the WF move reduced the cost as much as fivefold relative to standard shooting due to its essentially 100\% acceptance rate (Fig.~\ref*{SI:fig:shawf}b). The cost can be further reduced by preferentially shooting in higher path ensembles rather than selecting ensembles uniformly at random in $\infty$RETIS (lower and upper limits in Fig.~\ref{fig:combo}h,i). This cost reduction, however, also reduces exploration by the lower-residing replicas that may be important when a non-optimal order parameter is used or when multiple reaction channels exist.

To test the influence of the order parameter quality, $\lambda$ is rotated by an angle $\theta$ away from the initially utilized true reaction coordinate ($x$, $\theta=0^\circ$) towards the orthogonal direction ($y$, $\theta=90^\circ$) while retaining unambiguous definitions of states $A$ and $B$ (Fig.~\ref{fig:combo}g).
The total cost of sampling an $A{\rightarrow}B$ path changed little between $\theta=0^\circ$ and $\theta=60^\circ$, but increased sharply at larger angles until failure within the allotted number of MD steps (Fig.~\ref{fig:combo}i).
This robustness to imperfect order parameters 
can partially be attributed to replica exchange: the first $A{\rightarrow}B$ path may not necessarily originate from the highest path ensemble. Rather, shooting and exchange among intermediate ensembles help provide the first successful $A{\rightarrow}B$ path (Fig.~\ref*{SI:fig:irepflow}).
Additionally, while non-optimal order parameters may initially generate ``statistically rare'' $A{\rightarrow}B$ paths, continued epochs readily sample more equilibrated ones (Fig.~\ref{fig:combo}g).

The condition that valid paths must connect to state $A$
makes path sampling less susceptible to the well-known hysteresis problem caused by suboptimal reaction coordinates, which can severely reduce the efficiency of standard configuration-based biased sampling. In practice, this makes path sampling methods more robust:
although a better order parameter can still improve efficiency in path sampling methods, a poor one typically causes less severe efficiency loss.\cite{van_erp_efficiency_2006} The global character of the paths, with their persistent connection to state $A$, can be viewed as exploring a different type of history-dependent free-energy surface, in which the free-energy barrier remains robust to the choice of order parameter.\cite{van_erp_generalized_2026}

In more realistic systems, initial Infinit simulations may fail to reach state $B$ within a reasonable number of epochs.
Such failures can nevertheless be diagnostic.
By visually inspecting the generated trajectories and iteratively redefining the order parameter, Infinit simulations may be re-run until suitable pathways to state $B$ are identified. 
Based on our experience, common failures stem from the order parameter missing degrees of freedom (DOF), causing either a slow or impossible ``climb'' towards the transition state or exploration of unanticipated products, geometries, or metastable states.

\begin{figure}[t]
    \centering
    \includegraphics[width=\linewidth]{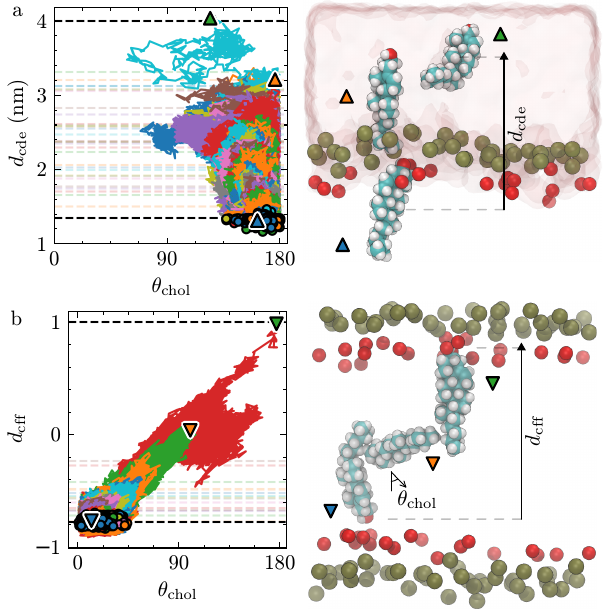}
    \caption{The sampling of cholesterol (a) desorption and (b) flip-flop.
    The cholesterol tilt ($\theta_\mathrm{chol}$) is shown to be relatively correlated with $d_\mathrm{cff}$ in cholesterol flip-flop, while relatively uncorrelated in cholesterol desorption $d_\mathrm{cde}$, defined in SI \ref*{SI:sec:cffe}.
    The colored curves, dotted lines, and circular scatter points are as described in Fig.~\ref{fig:combo}.
    The triangles indicate the CVs for the corresponding geometries of the reactive trajectory.
    Water is represented as a pink transparent block and only shown for the desorption case,
    and, apart from the translocating/escaping cholesterol, only the cholesterol oxygen and DPPC phosphate atoms are shown for clarity.
    }
    \label{fig:combo2}
\end{figure}

\section{Applications}
\label{sec:appl}
\noindent
We investigate Infinit's capabilities across a wide range of systems spanning coarse-grained (CG), all-atom (AA), quantum mechanics/molecular mechanics (QM/MM), density functional theory (DFT), and machine-learned potential (MLP) descriptions.
Using a single workstation or cluster node,
the majority of the examples presented here required
\textbf{at most 1-2} days of wall time to sample the first $A{\rightarrow}B$ path, where outliers involved applications with rough potential energy surfaces (PES) and the potential use of subpar CVs.
Consistent with Infinit's primary purpose of rapid mechanistic exploration, 
the following discussion focuses on our initial observations, with further specifics provided in the SI and rigorous mechanistic characterization is reserved for dedicated future studies.

\subsection{Permeation, flip-flop, pore formation, and desorption}
\noindent
Ligand permeation, lipid flip-flop, and pore formation are rare biological membrane processes that have recently been characterized using $\infty$RETIS and Infinit at the AA level \cite{safaei_exact_2025,zhang_membrane_2026}.
With CMD, observing permeation of 5-aminolevulinic acid (5-ALA) through a 64 dipalmitoylphosphatidylcholine (DPPC) bilayer is estimated to require ${\sim}1\,\mathrm{ms}$\cite{safaei_exact_2025},  and pore formation, which precedes flip-flop, requires ${\sim}0.2\,\mathrm{s}$ for a 128 dimyristoylphosphatidylcholine (DMPC) bilayer\cite{zhang_membrane_2026}.
On a modern GPU covering $500\,\mathrm{ns/day}$, %
observing even a single event would therefore require several years for permeation and more than a millennium for pore formation.
Yet, utilizing Infinit, a complete permeation event is observed within $1795\,\mathrm{ns}$ for the same 5-ALA system \cite{safaei_exact_2025}, a ${\sim}600$-fold cost reduction.
Similarly, a pore was opened using about $350\,\mathrm{ns}$ total simulation time in the original DMPC study \cite{zhang_membrane_2026}.
In this work, a pore was opened for a 128-lipid 3:1 DMPC:dimyristoylphosphatidylglycerol (DMPG) bilayer within $654\,\mathrm{ns}$, with flip-flop observed in subsequent epochs,
reducing the time for an $A{\rightarrow}B$ observation $10^{5}$-fold.
A permeation event at the CG level was likewise sampled quickly (Table~\ref{tbl:infinitstats}, SI \ref*{SI:sec:mper}--\ref*{SI:sec:cffe}).

To explore more membrane applications, two related processes for a 128-lipid 2:1 DPPC:cholesterol bilayer are considered: cholesterol desorption and flip-flop.
Both cases concern the rare movement of a cholesterol along the membrane normal,
which can be characterized through a simple order parameter describing the progress into the surrounding solvent, $d_\mathrm{cde}$, or towards the opposite leaflet, $d_\mathrm{cff}$
(Fig. \ref{fig:combo2}a,b). 
Requiring ${\sim}1$ day of simulation (Table \ref{tbl:infinitstats}), desorption is observed to occur rapidly (path length of $0.7\,\mathrm{ns}$ from state $A$ to $B$) and head-group first without significant tilting, while flip-flop proceeds via extended residence at the membrane center ($24.7\,\mathrm{ns}$).
While flip-flop may be more efficiently described as two separate sub-processes, crossing the membrane center ($ \theta_\mathrm{chol}=90^\circ$) still yielded only short $A{\rightarrow}A$ paths at the penultimate (green) epoch, hinting that other important DOF remain undescribed.

Although converged sampling was not performed here, this rapid, low-cost observation of both $A{\rightarrow}A$ and $A{\rightarrow}B$ paths delivered substantial insight for remarkably little investment, including evidence that $d_\mathrm{cde}$ and $d_\mathrm{cff}$ may be sufficient for their complete characterization in possible follow-up $\infty$RETIS production runs. 
More broadly, these applications demonstrate a practical route to observing a wide range of rare membrane and soft matter phenomena, even
without prior knowledge of
how they may occur.

\begin{figure*}[t]
    \centering
    \includegraphics[width=\linewidth]{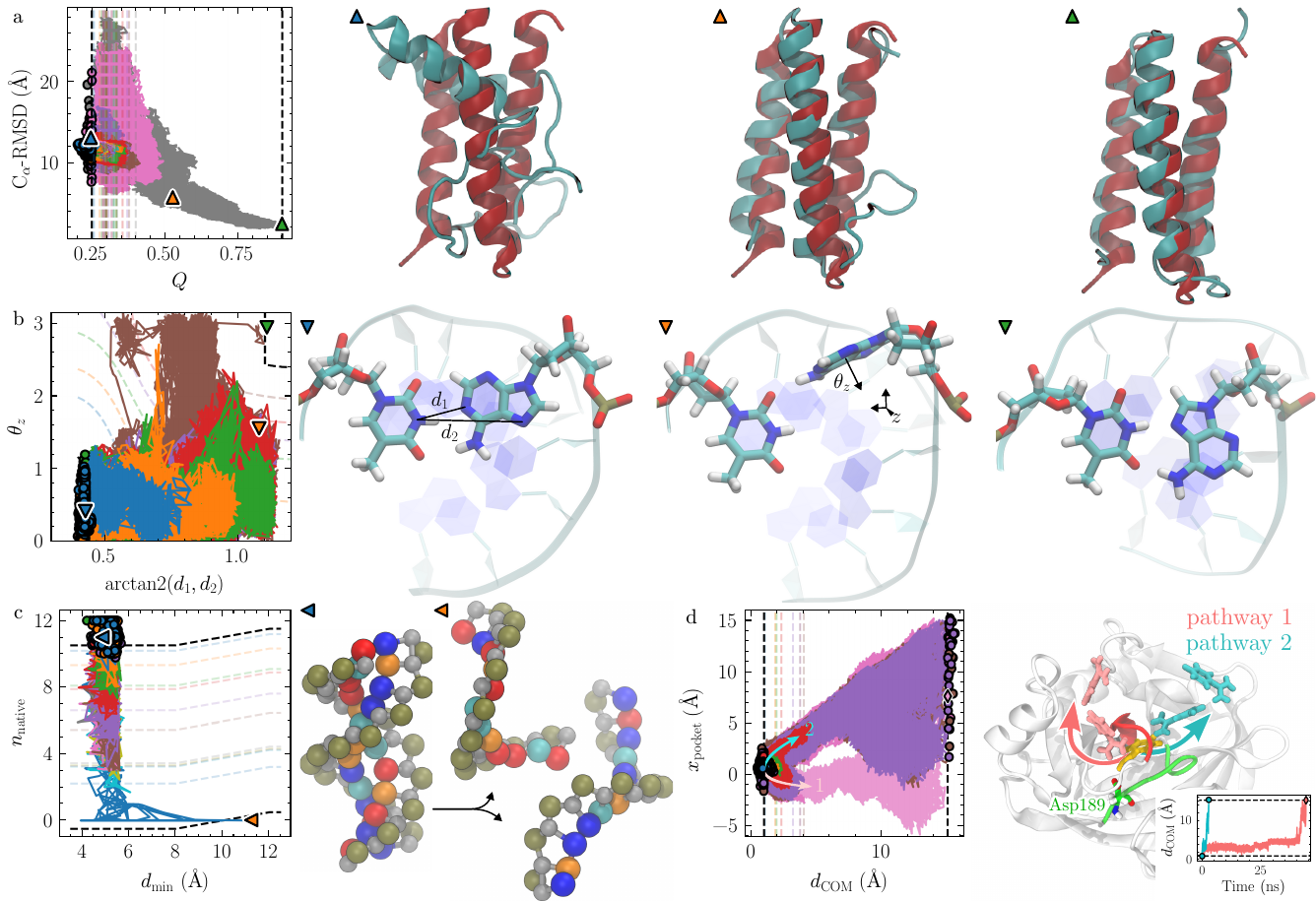}
    \caption{
    (a) The paths of protein 2A3D projected on the protein $\alpha$-carbon root mean square deviation (C$_\alpha$-RMSD) to the folded state, and the fraction of native contacts, $Q$. We note that the whole grey region (except in the top left corner) in the 2D plot corresponds to the single $A\rightarrow B$ path. The green Infinit protein geometries are visualized together with the red folded AlphaFold geometry.
    (b) For the DNA base-rolling transition, state $A$, the canonical Watson-Crick-Franklin (WCF) pairing, is defined by arctan2($d_1,d_2$) < 0.45, with $d_1$ representing a distance related to a hydrogen bond in the WCF state and $d_2$ a distance related to a hydrogen bond in the Hoogsteen state. After rolling of the adenine along the glycosidic bond, represented by $\theta_z$, the angle between the ring normal vector of the rolling base and the principal axis of the DNA duplex, state $B$ is characterized by arctan2($d_1,d_2$) > 1.1.
    (c) CG denaturation of two DNA strands, as projected onto the number of formed native base pairs $n_\mathrm{native}$ and the minimum distance between the two strands $d_\mathrm{min}$.
    (d) Unbinding of benzamidine from trypsin.
    The bound complex shows benzamidine (yellow) forming a salt bridge with residue Asp189 (green). Representative snapshots illustrate pathway 1 (pink) and pathway 2 (blue) with the inset showing their timescale difference.
    $x_\mathrm{pocket}$ was defined to distinguish the two pathways by tracking the direction of dissociation.
    The pink diamond marks the endpoint of the only sampled path belonging to pathway 1.
    }
    \label{fig:protein_dna}
\end{figure*}

\subsection{Protein, DNA, and ligand dynamics}

\noindent
Infinit's performance is examined on a number of more challenging biological processes: protein folding of an alpha helix (PDB entry 2A3D~\cite{walsh1999solution}) and a beta sheet (a truncated structure of PDB entry 2F21~\cite{jager2006structure}), DNA base-rolling and denaturation, 
and the unbinding of benzamidine from trypsin (BT) and of benzene from T4 lysozyme L99A (T4L),
see Fig.~\ref{fig:protein_dna}, Table \ref{tbl:infinitstats}, SI \ref*{SI:sec:protein-folding}--\ref*{SI:sec:t4l_benzene}.
Four of the AA level applications are discussed here.

For the proteins, the fraction of native contacts $Q$ is used as the order parameter and the native state is defined as the configuration produced by AlphaFold~\cite{jumper2021highly}. 
Infinit enables the folding of both proteins, requiring around a quarter of the simulation time (see Table~\ref{tbl:infinitstats}) compared to what would be required on average during a CMD simulation, which is ${\sim}21~\mu$s for protein 2F21, and ${\sim}27~\mu$s for protein 2A3D \cite{lindorff-larsen_how_2011}. We note that these simulations were run without the $[0^-]$ ensemble to speed up the process.

We also note that path sampling methods that sample complete trajectories are most efficient when there is a clear separation between the total path duration and the actual transition time. This separation is less pronounced for protein 2A3D, for which the duration of an $A{\rightarrow}B$ path ($1.1\,  \mu\mathrm{s}$; Table~\ref{tbl:infinitstats}) approaches the timescale of the folding transition itself. 
The duration of a folding path is an inherent property of the system, so we do not expect a more optimal order parameter to significantly reduce simulation time.

For DNA base-rolling, constructing the order parameter was more challenging and required iterative improvements (see SI~\ref*{SI:sec:dna}), as well as prematurely terminating and rejecting paths that exceeded 40 ns to avoid dwelling in metastable states. The final simulation that generated a reactive path was preceded by three less successful simulations; initially, only using the arctangent of two distances (see Fig.~\ref{fig:protein_dna}b) resulted in reaching state $B$ in order parameter space, but visual inspection revealed this $B$ state contained incorrectly formed hydrogen bonds and the adenine was still in WCF orientation.
Secondly, using the normal vectors between the base planes caused the wrong base to roll.
Third, a simple linear combination of the two
did not produce reactive paths.
Eventually, a non-linear combination of the arctangent and $\theta_z$, giving more importance to $\theta_z$ in later stages of the transition, produced an $A{\rightarrow}B$ path corresponding to
the previously determined outside mechanism \cite{vreede_atomistic_2019}.
In that study, the authors relied only on the arctangent for the TIS simulations, and applying Infinit may therefore require a more specific order parameter.

For the benzamidine trypsin (BT) unbinding process,
the COM distance $d_\mathrm{COM}$ between the ligand and C$_\alpha$ atoms of the binding pocket residues was considered as the order parameter
\cite{votapka_seekr_2017, ray_markovian_2021}.
Four different unbinding pathways have previously been identified\cite{sohraby_advances_2023, donyapour_revo_2019, miao_ligand_2020}, of which Infinit captured two during a single run.
The two sampled pathways 1 and 2 are labeled as in previous work \cite{sohraby_advances_2023, donyapour_revo_2019},
where pathway~2 was sampled first and is, on average, an order of magnitude shorter in trajectory length than pathway~1 (Fig.~\ref{fig:protein_dna}).
This length %
difference stems from the larger number of metastable states visited during the transition and their residence times, causing pathway~1 to be sampled only after a substantially longer simulation time (Table~\ref{tbl:infinitstats}).
To mitigate excessive computational resources expended on trajectories trapped in metastable states, paths exceeding 20 ns were also rejected here.
Overall, despite 
the presence of multiple unbinding mechanisms,
a simple geometric CV ($d_\mathrm{COM}$) proved sufficient for Infinit to discover two unbinding mechanisms, albeit with increased computational cost when pathways contain metastable states between $A$ and $B$.

\begin{figure*}[t]
    \centering
    \includegraphics[width=\linewidth]{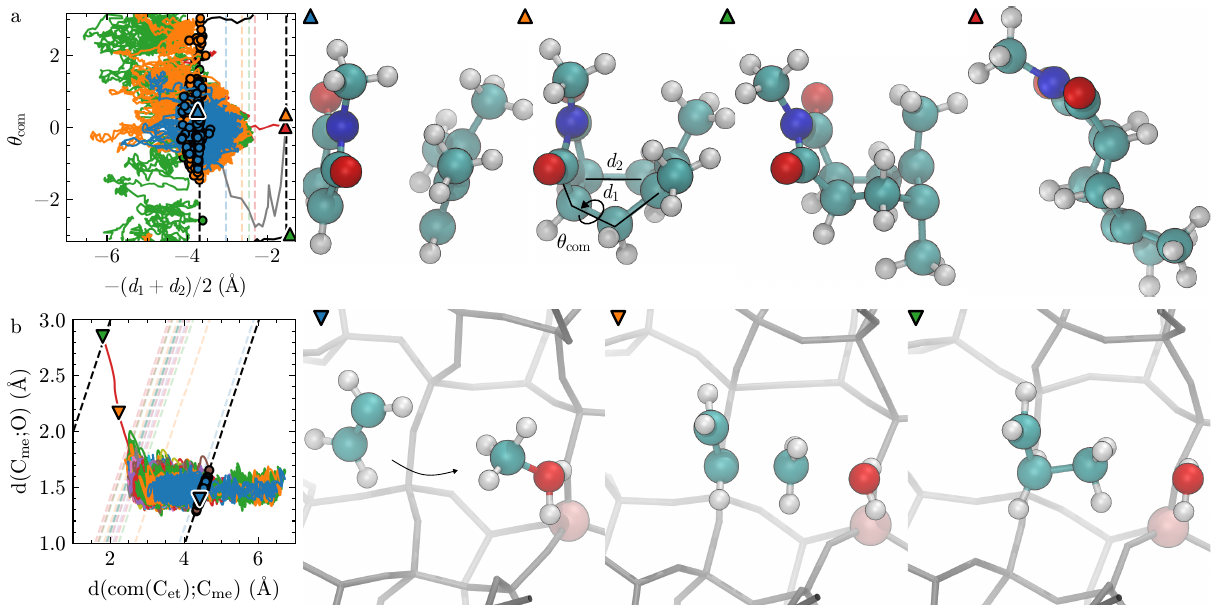}
    \caption{The sampling of (a) solvated Diels-Alder reactions and (b) ethene methylation reactions.
    (a)
    Minimizing the $d_1$ and $d_2$ distances, the final product observed in the Diels--Alder reaction depends on the initial orientation of the diene relative to the dienophile (endo orange, exo red), and the initial configuration of the diene (trans green, cis orange and red) if interfaces are updated aggressively. With less aggressive updating schemes, the expected endo/exo products are recovered, while the rare and unexpected trans product is not observed.
    (b) By decreasing the distance of the ethene center of mass $\mathrm{com}(C_\mathrm{et})$ with the methanol carbon and increasing the methanol C-O bond distance, ethene becomes methylated. 
    }
    \label{fig:ai_combo}
\end{figure*}

\subsection{Chemical reactions}
\noindent

Chemical reactions are observed particularly quickly: an $A{\rightarrow}B$ event is observed in about one day with DFT (water autoionization) and considerably less for the MLP or QM/MM applications (ethene/ethoxide and Diels-Alder reactions), see Fig.~\ref{fig:ai_combo}, SI \ref*{SI:sec:h2o}, \ref*{SI:sec:diels-alder}, \ref*{SI:sec:mlp}, Table \ref{tbl:infinitstats}.
The former two applications have previously been studied with $\infty$RETIS \cite{moqadam_local_2018,zhang_highly_2024,bocus_dynamically_2026}, so the latter is discussed here.

We consider QM/MM simulations
of a solvated Diels-Alder reaction where the reacting molecules are treated at the DFTB3 level (Fig.~\ref{fig:ai_combo}a, SI \ref*{SI:sec:diels-alder}).
The reaction has four channels, yielding four different products depending on the orientation of the diene relative to the dienophile (endo/exo products, orange/red labels in Fig.~\ref{fig:ai_combo}a) and the angle between the two CH$_2$-groups along the central single bond of the diene (2 trans products, green label). We find that the first reactive products are determined by the initial diene/dienophile configuration when few MC moves are performed per Infinit epoch.
With more MC moves per epoch, the products end up in either the endo or exo channels, whereas the much rarer trans product is not observed.
As such, there is a trade-off between barrier exploration and sampled channel, though multiple geometries may be seeded into Infinit step II to better explore multiple reaction channels.

\subsection{Crystal nucleation and cellulose dissolution}

\noindent

\begin{figure}[t]
    \centering
    \includegraphics[width=\linewidth]{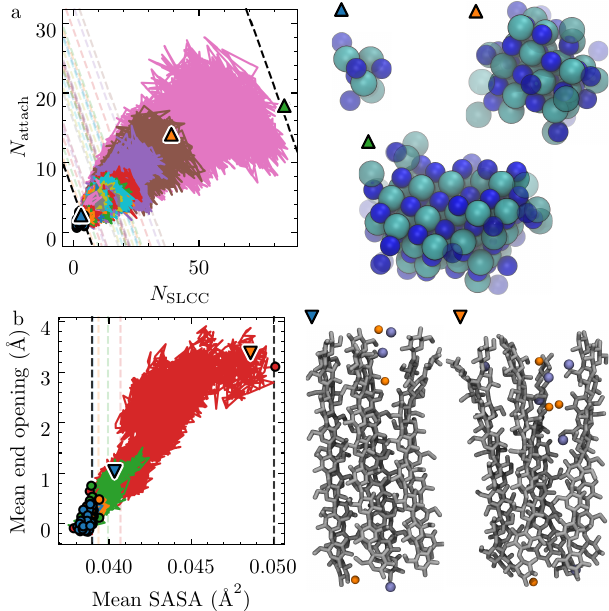}
    \caption{
	    (a) The crystal nucleation of an aqueous NaCl solution. $N_\mathrm{SLCC}$ defines the number of the biggest cluster of crystalline ions in the solution and $N_\mathrm{attach}$ describes the partial contribution of non-crystalline ions close to the $N_\mathrm{SLCC}$ cluster.
        The sodium and chloride ions are colored in blue and teal, with the non-crystalline ions being colored as partially transparent. 
        (b) The dissolution of a cellulose fibril in ionic liquid [EMIM][OAc], projected onto the mean solvent-accessible surface area (SASA) per cellulose atom, and the mean opening distance at the unzipping end.
        The selected configurations illustrate the permeation of acetate anions and imidazolium cations into the fibril, represented by ice-blue and orange van der Waals spheres.
    }
    \label{fig:combo_sol}
\end{figure}

Finally, two phase transformations are considered: the nucleation of a NaCl crystal that is discussed here, and the dissolution of cellulose in the SI (Fig.~\ref{fig:combo_sol}, SI \ref*{SI:sec:cellulose}, \ref*{SI:sec:nacl}).

Adapting the NaCl nucleation setups of recent TIS studies \cite{hantal_nucleation_2026, minh_role_2026}, Infinit is applied to crystallize a supersaturated aqueous NaCl solution at the AA level,
using the number of ions in the largest connected solid-like crystalline cluster $N_\mathrm{SLCC}$ \cite{hantal_nucleation_2026, jiang_forward_2018,minh_role_2026}.
To soften this discrete CV, $\lambda=N_\mathrm{SLCC}+N_\mathrm{attach}$ is used, where $N_\mathrm{attach}$ assigns a partial contribution to ions that may join the cluster identified by $N_\mathrm{SLCC}$.
In Fig.~\ref{fig:combo_sol},
the pink region sampled by the last epoch is visited mainly by the sampled $A{\rightarrow}B$ path, suggesting that the transition state depends not only on the size of the nucleus, $N_\mathrm{SLCC}$, but also on its local ion neighbors, $N_\mathrm{attach}$.

\begin{table}[h]
\caption{
The first sampled $A{\rightarrow}B$ path length ($\tau_{A\rightarrow B}$) and its associated total cost in MD timesteps ($\tau_\mathrm{sim}$) and wall time ($\tau_\mathrm{wall}$) across the Infinit applications are presented here.
As performance depends on hardware (detailed in the SI), the wall time values should only be taken as a rough reference.
As phospholipid flip-flop and BT ligand unbinding 1 occur in the same Infinit simulation after phospholipid pore formation and BT ligand unbinding 2, costs are cumulative.
For water autoionization, where ions may drift farther and farther away, we simply list the farthest $A{\rightarrow}A$ path reached as the $\tau_{A\rightarrow B}$ path.
}
\begin{tabular}{@{}lrrrr@{}}
\toprule
Rare Event & $\tau_{A\to B}$ & $\tau_{\mathrm{sim}}$ & $\tau_{\mathrm{wall}}$ (d) \\
\midrule
 Phospholipid pore formation & 6.2 ns & 654 ns & 0.8 \\
 Phospholipid flip-flop & 6.7 ns & 887 ns & 1.1 \\
 Cholesterol flip-flop  & 24.7 ns & 207 ns & 0.5\\
 Cholesterol desorption& 0.7 ns & 514 ns & 1.1\\
 AA membrane permeation & 16.0 ns & 1795 ns & 1.2 \\
 CG membrane permeation & 0.7 ns & 502.4 ns & 0.2 \\
 DNA base-rolling & 26 ns & 4500 ns & 1.5 \\
 DNA denaturation & 2.02 ns & 150 ns & <0.1 \\
 2F21 protein folding & 51 ns & 5000 ns & 1.1\\
 2A3D protein folding & 1100 ns & 6400 ns & 3.7 \\
 BT ligand unbinding 2 &2.8 ns& 58.4 ns& 0.1\\
 BT ligand unbinding 1 &44.0 ns& 1573 ns & 2.1\\
 T4L ligand unbinding  & 3.1 ns&  239 ns & 0.2 \\
 NaCl nucleation & 29.0 ns & 163.7 ns & 0.1 \\
 Cellulose dissolution & 84 ns & 346 ns & 0.7 \\
 Diels-Alder reaction & 0.43 ps & 5500 ps&  0.2 \\
 Water autoionization & 0.66 ps & 42.8 ps & 1.1\\
 Ethene methylation & 0.20 ps & 515.4 ps & 0.3 \\
 Ethene to ethoxide & 0.09 ps & 140.1 ps & 0.1 \\
 Ethoxide to ethene & 0.49 ps & 78.4 ps& 0.1 \\
 \bottomrule
\end{tabular}
\label{tbl:infinitstats}
\end{table}

\section{Discussion}
\noindent

\noindent

\noindent
Through iterative $\infty$RETIS simulations, Infinit enables fast exploration of rare-event dynamics without imposing significant prerequisites.
To the best of our knowledge, the applications presented here constitute the most extensive and diverse demonstration of how unbiased $A{\rightarrow}B$ trajectories can be sampled at remarkably low computational and wall-time cost.
This performance can be attributed to TIS and its numerous advancements, including replica exchange and high-acceptance shooting moves, where the wall-time cost can be reduced further with additional hardware given the parallelizability of $\infty$RETIS.
We therefore expect that much of the research still relying on long, expensive CMD for rare event observation could obtain comparable mechanistic insight at a fraction of that time
\cite{rizo_molecular_2024,mallick_multi-proton_2025}.

Using unbiased dynamics to explore and escape state $A$ is, however, not new.
Progressively advancing trajectories along an order parameter is also the principle behind methods like forward flux sampling  \cite{allen_forward_2009}, adaptive multilevel splitting \cite{cerou_adaptive_2019} and weighted ensemble \cite{zuckerman_weighted_2017}. 
These splitting methods assemble $A{\rightarrow}B$ transitions by branching, cloning, and pruning short segments propagated forward in time, without ever resampling their history.
Consequently, inadequate sampling in $A$, or a poor order parameter, cannot be corrected at later stages, and the resulting transition paths are often strongly correlated through shared ancestry \cite{van_erp_dynamical_2012}.
Selection-based approaches like PaCS-MD \cite{ikizawa_pacs-toolkit_2024} and PathGennie \cite{maity_pathgennie_2025} enable fast exploration, but do not sample a well-defined path ensemble.
In contrast, Infinit samples complete paths by Monte Carlo moves in path space that include backward integration, allowing the path ensemble to relax as the exploration proceeds.
Moreover, its resulting paths and interfaces directly enable the running of a production $\infty$RETIS simulation, allowing exact computation of rates and free-energy profiles without further setup.

In contrast to recent approaches that delegate sampling to a neural-network-learned committor that primarily only predicts commitment to $A$ or $B$
\cite{jung_machine-guided_2023,tang_breaking_2026,breebaart_combining_2026}, 
Infinit enabled the crossing of the transition state in all the applications presented here using only interpretable, non-optimal CVs.
We consider this advantageous, because these results indicate that learning the committor or access to the perfect reaction coordinate is not necessary for efficient sampling.
For complex processes where suitable CVs may be unclear, however, incorporation of the committor \cite{jung_machine-guided_2023,breebaart2026understanding} or machine-learned CVs \cite{bonati_unified_2023} into Infinit would likely be highly useful, though at the possible loss of direct interpretability.
An automated alternative could be to delegate CV proposal and execution of Infinit simulations to autonomous coding agents \cite{ghareeb_multi-agent_2026}.
Finally, Infinit could also be extended to enable adaptive, multi-state discovery \cite{rogal2008multiple,swenson2014replica, du_adaptive_2013, zhu_unbiased_2025}
that together avoid the problem of intermediate metastable states while enabling fast discovery of both rare and slow pathways and CVs that describe them.

\appendix

\section{Two-dimensional double-well benchmark}
\label{sec:infbh}

\noindent
For the data of Fig.~\ref{fig:combo}, Langevin dynamics was simulated using the ASE molecular dynamics engine \cite{hjorth_larsen_atomic_2017} with timestep $\Delta t=0.05$ and friction coefficient $\gamma=0.3$, specified in ASE's native unit system.
The particle, assigned the default mass of a helium atom ($m=4.002602\,\mathrm{u}$), evolved in the two-dimensional potential,
\begin{equation}
\label{eq:2dpot}
U_{\rm 2D}(x, y)=x^4+y^4-2x^2
\end{equation}
which has minima at $(x,y)=(\pm1,0)$ separated by a barrier $\Delta U=1$ at $x=0$ in the $x$ direction.
The progress between the two states was measured using
\begin{equation}
    \lambda_\mathrm{2D}(x, y, \theta) = x\cos(\theta) + y\sin(\theta)
\end{equation}
where $\theta=0^\circ$ corresponds to the true reaction coordinate and
$\theta=90^\circ$ becomes the orthogonal dimension.

To examine the dependence on barrier height,
we set $\theta=0^\circ$, $\lambda_A=-0.99$, $\lambda_B=1.0$ and varied the temperature to obtain dimensionless barriers $\beta\Delta U_\mathrm{2D}\in\{5,10,15,20,30,50,75,100\}$.
To examine sensitivity to the order parameter, we fixed $\beta\Delta U=15$ and  considered state $A$ to be $x<-0.9$, state $B$ to be $x>1.0$ and $\lambda_\mathrm{2D}$ otherwise. 
We then
varied $\theta\in\{0^\circ,10^\circ,\ldots,80^\circ\}$.

Infinit used $P_L=0.3$ and 50 MC moves per epoch, for a total limit of 200 epochs.
To compute error bars, 20 independent Infinit trials were performed for every data point in Fig.~\ref{fig:combo}h,i.
A trial was successful when generating an $A{\rightarrow}B$ path and was stopped immediately thereafter. Computational cost was defined as the total cumulative number of PES evaluations generated by Infinit simulation.
The MFPT scatter points shown in Fig.~\ref{fig:combo}h were estimated from 20,000 MC-move production $\infty$RETIS simulations.

\section{Ensemble selection and path-generation moves}
\label{methods:enss}
\noindent
During an $\infty$RETIS simulation, path-generation moves typically run on randomly selected ensembles.
As the number of path ensembles increases during ongoing Infinit simulations, the fraction of high “frontier” path ensembles exploring higher $\lambda_\mathrm{max}$ decreases, causing Infinit to devote less effort to advancing $\lambda_\mathrm{max}$.
For the 2D potential example, the total cost is reduced by a factor of $\approx1.6$ at 100 $k_BT$ by linearly scaling the ensemble selection probability with ensemble order within the $\infty$RETIS algorithm, ensuring that higher path ensembles have a higher probability of selection.
For example, with 3 path ensembles, the probability of choosing $[0^-]$, $[0^+]$, and $[1^+]$ goes from uniform to $1/6$, $2/6$, and $3/6$. 
We name the uniform and linear selection probability schemes Infinit$_0$ and Infinit$_1$, respectively. Higher-order weighting schemes, such as quadratic (Infinit$_2$), can also be used, but with the larger downside of shooting even less in the lower ensembles that may be important for systems with multiple pathways. The cost of Infinit$_2$ is reduced by a factor of $\approx2.0$ relative to Infinit$_0$. Yet, for more complex systems where an optimal order parameter is unknown, we expect slower path exploration can be favorable. This is analogous to the cooling rate in simulated annealing, where cooling too quickly can trap the system in local minima, while cooling too slowly increases computational cost.
Infinit$_0$ and Infinit$_2$ are shown as the upper and lower curves in Fig.~\ref{fig:combo}h, i.

The current recommended $\infty$RETIS settings are to run the standard shooting move (SH) in the $[0^-]$ and $[0^+]$ ensembles while running the WF move in the other $[i^+]$ ensembles \cite{zhang_highly_2024}.
To assess the advantage of running WF moves that minimize rejection over the standard shooting move, another series of 20 Infinit simulations were performed for the 2D potential using the ideal order parameter with different barrier heights, where only the SH move was run with Infinit$_1$ (Infinit$_{1\mathrm{sh}}$) and compared the result with the Infinit$_1$ simulations running the standard SH + WF settings (Fig.~\ref*{SI:fig:shawf}). For two individual Infinit trials, the comparison shows that running SH alone yields a 20\% acceptance rate for a system with a 75 $ k_BT$ barrier and a substantially higher simulation cost to create the first $A{\rightarrow}B$ trajectory. At the 100 $k_BT$ data point, running with WF moves reduces the cost by a factor of $\approx5$ compared with using only SH moves.

\section{Software, applications, and source data}

The $\infty$RETIS algorithm \cite{roet_exchanging_2022,zhang_highly_2024} is implemented in the open-source Python package \textit{infretis} available on GitHub\cite{infretis2026software}, which is currently interfaced with MD engines like GROMACS \cite{abraham_gromacs_2015}, OpenMM \cite{eastman_openmm_2010}, CP2K\cite{kuhne_cp2k_2020}, Amber \cite{case_amber_2005} and ASE \cite{hjorth_larsen_atomic_2017} that were utilized to drive the MD in our presented applications.
Analysis of $\infty$RETIS results, including the calculation of e.g.\ crossing probabilities, is explained in previous work \cite{van_erp_generalized_2026}, with corresponding analysis scripts in a separate Python package \textit{inftools}.
Infinit is also implemented in \textit{inftools} \cite{infretis2026software}, and functions primarily as a wrapper that automatically runs $\infty$RETIS simulations using \textit{infretis}.
Input files for all simulations are included in
\url{https://doi.org/10.5281/zenodo.25316503}
and are described in the accompanying SI.

VMD \cite{humphrey_vmd_1996} is used to render the 3D visualizations.

\begin{acknowledgments}
\noindent
This work was supported by the Research Council of Norway FRIPRO project numbers 355155 and 353364, and JSPS KAKENHI grant numbers JP25K24784, JP25K01729, and JP26K22773.
M.B. wishes to thank the Research Foundation—Flanders (FWO) for a junior postdoctoral fellowship (grant n. 1269725N). Some of the computational resources (Stevin Supercomputer Infrastructure) and services used in this work were provided by the VSC (Flemish Supercomputer Center), funded by Ghent University, FWO, and the Flemish Government-department EWI.
Calculations were also performed at the facilities of the Research Center for Computational Science, Okazaki, Japan (Project 26-IMS-C087), the Institute for Solid State Physics, University of Tokyo, Japan (ISSPkyodo-SC-2026-Ea-0003).
A.G., S.S., and E.W. acknowledge funding of the FWO (projects G002520N, G094023N, and K222825N), BOF of Ghent University, and the European Union (ERC Consolidator grant, 101086145 PASTIME).
L.B. thanks Rik Breebaart for valuable discussions on DNA base-rolling.

\end{acknowledgments}

\bibliography{references2}
\end{document}

\setcounter{page}{1}
\setcounter{figure}{0}
\setcounter{table}{0}

\include{newcommands}

\title{Supporting information:\\
Making rare events routine observations in molecular dynamics}
\author{Lukas Baldauf}
\affiliation{Norwegian University of Science and Technology, Department of Chemistry and Biomedical Science,
NO-7491 Trondheim, Norway}
\author{Massimo Bocus}
\affiliation{Center for Molecular Modeling, Ghent University, Technologiepark 46, 9052 Zwijnaarde, Belgium}
\author{An Ghysels}
\affiliation{IBiTech - BioMMedA group, Ghent University, Corneel Heymanslaan 10, entrance 97, 9000 Gent, Belgium}
\author{Anders Lervik}
\affiliation{Norwegian University of Science and Technology, Department of Chemistry and Biomedical Science,
NO-7491 Trondheim, Norway}
\author{Simen Ziel Michler}
\affiliation{Norwegian University of Science and Technology, Department of Chemistry and Biomedical Science,
NO-7491 Trondheim, Norway}
\author{Sina Safaei}
\affiliation{IBiTech - BioMMedA group, Ghent University, Corneel Heymanslaan 10, entrance 97, 9000 Gent, Belgium}
\author{Wataru Shinoda}
\affiliation{Research Institute for Interdisciplinary Science, Okayama University, Okayama 700-8530,
Japan}
\author{Titus S. van Erp}
\email{titus.van.erp@ntnu.no}
\affiliation{Norwegian University of Science and Technology, Department of Chemistry and Biomedical Science,
NO-7491 Trondheim, Norway}
\author{Stan A.T. van Kraaij}
\affiliation{Computational Chemistry, Van 't Hoff Institute for Molecular Sciences, University of Amsterdam, Amsterdam, The Netherlands}
\author{Jocelyne Vreede}
\affiliation{Computational Chemistry, Van 't Hoff Institute for Molecular Sciences, University of Amsterdam, Amsterdam, The Netherlands}
\author{Elias Wils}
\affiliation{IBiTech - BioMMedA group, Ghent University, Corneel Heymanslaan 10, entrance 97, 9000 Gent, Belgium}
\author{Daniel T. Zhang}
\email{daniel.t.zhang@ntnu.no}
\affiliation{Norwegian University of Science and Technology, Department of Chemistry and Biomedical Science,
NO-7491 Trondheim, Norway}
\affiliation{Research Institute for Interdisciplinary Science, Okayama University, Okayama 700-8530,
Japan}

\maketitle

\tableofcontents

\newpage
\section{Additional results for the 2D potential}
\begin{figure}[htb]
    \centering
    \includegraphics[width=1.0\linewidth]{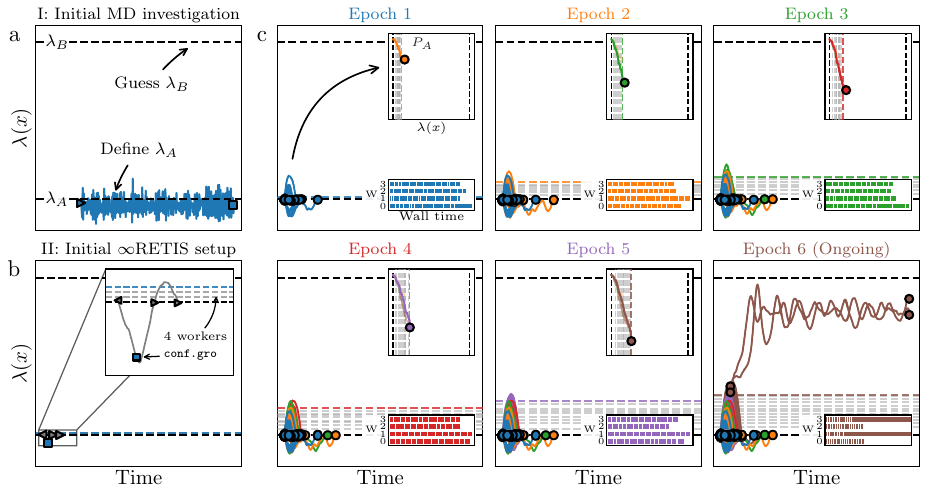}
    \caption{A step-by-step illustration of the current Infinit implementation investigating the mechanistic pathway towards an unknown state $B$ given a known state $A$. (a) The pre-Infinit investigation (step I in the main text), where the system will stay propagating within the initial state $A$ for the duration of the CMD simulation. Given this trajectory, state $A$ can be characterized, and an order parameter $\lambda(x)$ can be proposed to separate state $A$ and state $B$.
    This allows defining a value for $\lambda_A$, while $\lambda_B$ must be guessed as state $B$ is unknown. (b) The first part of the Infinit implementation (step II). Given the $\infty$RETIS and Infinit variables, including the use of 4 workers and an input geometry \emph{conf.gro},
    valid $A{\rightarrow}A$ paths, interfaces and path ensembles can be constructed.
    (c) The iterative running of short $\infty$RETIS simulations (repetitions of steps III-V). 
    Given the setup of (b), the first $\infty$RETIS simulation is performed in epoch 1, where the lower inset shows the moves carried out by each of the four workers over time. The crossing probability can consequently be calculated (upper inset), allowing the automatic placement of new interfaces (dashed gray, and colored for the next-to-last interface) and the starting point for the next epoch.
    This is shown until the ongoing epoch 6, which appears to have two workers exploring state $B$, and demonstrate that $\lambda_B$ was initially set too high.
    }
    \label{fig:detailed_infinit}
\end{figure}

\begin{figure}[htb]
    \centering
    \includegraphics[width=0.6\linewidth]{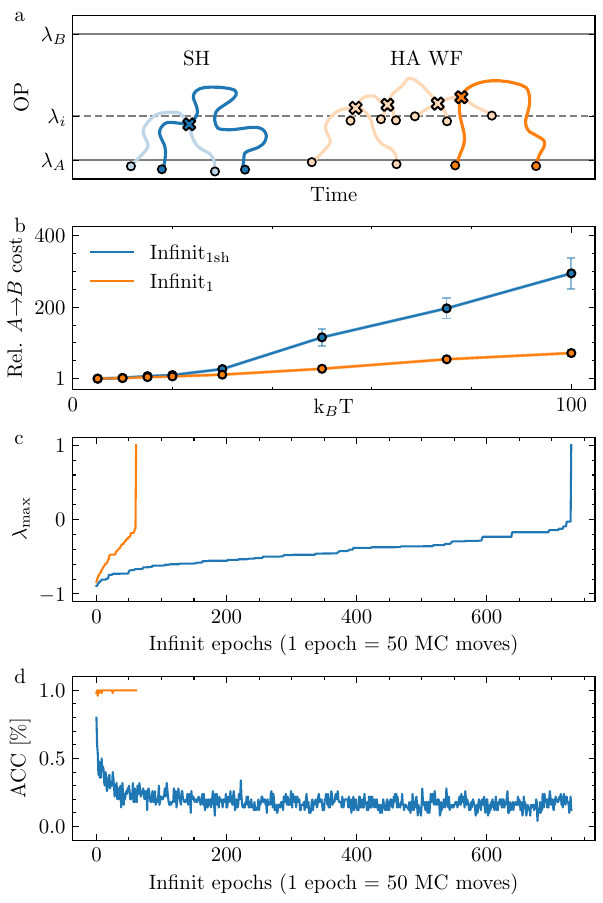}
    \caption{(a) An illustration of the standard shooting move (SH) and the high-acceptance wire-fencing move (HA WF) performed with 4 subpaths. (b) The relative scaling cost for generating a reactive path versus barrier height, here comparing Infinit with preferential selection of higher path ensembles  (Infinit$_1$) versus Infinit$_1$ performing only SH moves (Infinit$_{1\mathrm{sh}}$). Both use the perfect reaction coordinate $x$ as the order parameter, with $\lambda_A=-0.99$ and $\lambda_B=1.0$.
    The error bars are the standard deviation of 20 Infinit trials per scatter point.
    (c) For a single Infinit trial exploring a $75\,k_BT$ barrier, the running $\lambda_\mathrm{max}$ is plotted versus each Infinit epoch (that performs 50 MC moves). (d) For the same Infinit trial, the average acceptance probability is shown for each Infinit epoch. 
    }
    \label{fig:shawf}
\end{figure}

\begin{figure}[htb]
    \centering
    \includegraphics[width=0.6\linewidth]{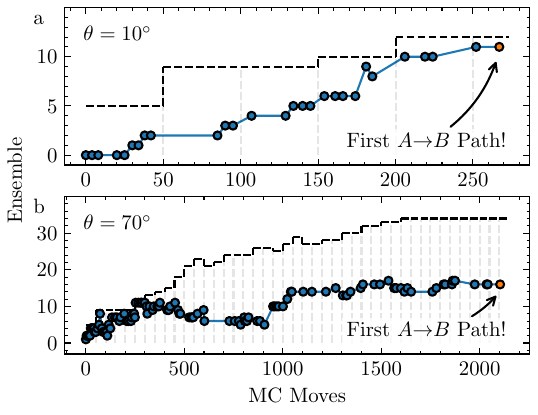}
    \caption{The flow across ensembles for the replica eventually generating the first $A{\rightarrow}B$ path in trial 15 $k_BT$ barrier  $U_\mathrm{2D}$ Infinit$_0$  simulations using $\lambda_\mathrm{2D}$ with (a) $\theta=10^\circ$ and (b) $\theta=70^\circ$.
    The horizontal black dotted lines indicate the total number of ensembles defined for the individual Infinit steps, where the ensemble y-labels 0, 1, and 2 refer to $[0^-]$,  $[0^+]$ and $[1^+]$, and so on.
    The vertical gray dotted lines indicate each Infinit epoch.
    The blue/orange points indicate a successive shooting move for the replica.
    In (b), where the order parameter was deliberately chosen to be poor, the first reactive path emerged from an intermediate ensemble rather than one of the highest ones, indicating that the lower-index ensembles, being less constrained to advance along a suboptimal order parameter, provide valuable exploration of orthogonal degrees of freedom.
    }
    \label{fig:irepflow}
\end{figure}

This section provides additional data for the 2D example potential, where Fig.~\ref{fig:detailed_infinit} shows a more detailed illustration of the Infinit procedure, which was outlined in steps I--V and Fig.~\ref{MS:fig:combo} of the main text. Fig.~\ref{fig:shawf} compares Infinit simulations run with either shooting or wire-fencing moves across various metrics for the same 2D potential. Fig.~\ref{fig:irepflow} illustrates how the path that eventually became the first reactive path evolved through the ensembles from the initial configuration.

\newpage

\newpage

\newpage

\section{Additional details for the application studies}

\noindent 
All Infinit simulations were performed using the \texttt{infretis} Python package running $\infty$RETIS together with the \texttt{inftools} package \cite{infretis2026software} as stated in the methods section in the manuscript.
The following files must be prepared to run an Infinit simulation:
\begin{enumerate}
    \item  An input toml file (e.g. \textit{infretis0.toml}) containing the $\infty$RETIS and Infinit simulation settings like number of workers, $\lambda_A$, $\lambda_B$, subcycles (trajectory dump frequency) and number of WF jumps.
    \item A python implementation of the order parameter (e.g. \textit{orderp.py} to be imported by the \texttt{infretis} program).
    \item The files to drive the actual MD, including an equilibrated configuration of the system. This depends on the MD software to be used.
\end{enumerate}
The files required for running the Infinit simulations described in this manuscript are available at Zenodo (\url{https://doi.org/10.5281/zenodo.25316503}), with their Infinit descriptions listed in Tables \ref{tbl:infinitsettings} and \ref{tbl:infinitsettings2}.
The trained zeolite MLP is available in a separate repository \cite{bocus_supporting_2026}.

We also note that in the \texttt{infretis} software, the order parameter $\lambda$ must increase from state $A$ to state $B$, i.e. $\lambda_A<\lambda_B$.
If the coordinate describing the studied process decreases along the transition, for example the reduction of a bond distance $d_\mathrm{bond}$ that is small in $B$, one can therefore use $\lambda=-d_\mathrm{bond}$.
In addition to the main order parameter $\lambda$, further CVs that do not influence the sampling can be defined, which are then computed and recorded on the fly alongside $\lambda$.

\begin{table}[p]
\caption{
This table lists the settings used for the Infinit simulations, describing the Infinit scheme (ensemble picking scheme), terminal interfaces $\lambda_A$ and $\lambda_B$, the cap interface for the WF move $\lambda_\mathrm{cap}$ \cite{zhang_enhanced_2023}, the user-set local crossing probability $P_L$ and the MC moves performed in the $\infty$RETIS simulations per epoch.
Typically we set the same number of moves for any epoch, but we have also used a variable number as well, with the last number listed being repeated if further epochs are performed.
}
\begin{tabular}{@{}ccccccp{0.25\linewidth}@{}}
\toprule
Rare event
& Scheme
& $\lambda_A$
& $\lambda_\mathrm{cap}$
& $\lambda_B$
& $P_L$
& MC moves per epoch \\
\midrule
Phospholipid pore formation & Infinit$_0$ & -22 & --- & -0.1 & 0.25 & 50 \\
Phospholipid flip flop & Infinit$_0$  & -22 &  ---& -0.1 & 0.25 & 50\\
Cholesterol flip flop & Infinit$_0$ & -0.775 & --- & 1.0 &  0.3 & 50 \\
Cholesterol desorption & Infinit$_0$  & 1.35 & --- & 4.0 & 0.25 & 50 \\
Membrane permeation AA & Infinit$_0$  & -24.0 & 5.0 &24.0 & 0.3 & 100 \\
Membrane permeation CG & Infinit$_0$  & -24.0 & 10.0 & 24.0 & 0.3 & 50, 100, 250 \\
DNA base-rolling & Infinit$_0$& 0.43 & --- & 8.86 &  0.3 & 200, 4$\times400$, 1000\\
DNA denaturation & Infinit$_0$ & -11.5 & --- & -0.5 & 0.25 & 3x50, 2x100, 5x50, 7x100\\
Protein folding 2F21 & Infinit$_1$&  0.25 & --- & 0.9 & 0.3 & 50, 160 \\
Protein folding 2A3D & Infinit$_1$&  0.25 & --- & 0.9 & 0.3 & 50, 160 \\
BT Ligand unbinding 2 & Infinit$_0$ & 1.0 & --- & 15.0 & 0.3 & 50, 100, 250, 500\\
BT Ligand unbinding 1 & Infinit$_0$ & 1.0 &--- & 15.0 & 0.3 & 50, 100, 250, 500\\
T4L--benzene unbinding & Infinit$_0$ & 0.3 & 1.2 & 2.0 & 0.3 & 80, $3\times160$, $4\times300$, 600 \\
NaCl nucleation & Infinit$_2$  & 5.5 & --- &100.5 & 0.3 & 50 \\
Water autoionization  & Infinit$_0$  & 1.050 & --- & 20.0 & 0.3 & 50 \\
Cellulose dissolution & Infinit$_0$ & 3.9 & --- & 5.0 & 0.3 & $5 \times 100$ \\
Diels-alder reaction & Infinit$_0$  & -3.7 & -2.0 & -1.55 &  0.3 & 80, 280 \\
Ethene methylation & Infinit$_0$  & -3.0 &  0.5 & 1.0 & 0.3 & 50\\
Ethene to ethoxide & Infinit$_0$  &  2.6 &  3.8 & 4.1 & 0.3 & 50\\
Ethoxide to ethene & Infinit$_0$  & -4.1 & -2.7 & -2.6 &0.3 & 50\\
\bottomrule
\end{tabular}
\label{tbl:infinitsettings}
\end{table}
\clearpage
\begin{table}[p]
    \centering
    \caption{Hardware used for the individual Infinit simulations.}
\begin{tabular}{@{}l p{0.75\linewidth}@{}}
\toprule
Hardware ID & Hardware description \\
\midrule
H1 & 1 node consisting of 2 NVIDIA GeForce RTX 4080 GPUs and an 18-core Intel(R) Xeon(R) w5-2565X CPU\\
H2 & 1 node consisting of 1 NVIDIA GeForce RTX 4090 and a 32-core Intel Core i9-14900K \\
H3 & 1 node consisting of a 64-core AMD EPYC 7763 CPU \\
H4 & 1 node consisting of 2 NVIDIA RTX 5090 GPUs and a 16-core AMD Ryzen 9 9950X3D CPU \\
H5 & Slurm allocation of 1 NVIDIA RTX PRO 5000 Blackwell GPU and 4 cores on a shared node \\
H6 & 1 node consisting of 1 NVIDIA H100 NVL GPU and a 48-core AMD EPYC 9454P CPU \\
H7 & 1 LUMI-G node with four AMD MI250X GPU modules (eight GCDs) and one 64-core AMD EPYC 7A53 CPU. \\
H8 & 1 node consisting of a 32-core Intel Xeon Gold 6430 CPU \\
H9 & Slurm allocation of one NVIDIA GeForce RTX 3090 with 16 AMD EPYC 7713 cores on a shared node\\
\bottomrule
\end{tabular}
    \label{tab:hardware}
\end{table}

\clearpage
\begin{table}[p]
\caption{
$\infty$RETIS settings.
Workers are divided to use hardware as equally as possible. For example, we would have 4 workers share 1 of the 2 available GPUs and have 2 CPU cores each for 8 total workers running individual, parallel GROMACS MD on H1 hardware.
NVIDIA's Multi-Process Service is also activated when possible, allowing better performance between individual MD processes sharing the same GPU.}
\begin{tabular}{@{}cccccccc@{}}
\toprule
Rare event
& Subcycles
& $N_\mathrm{jump}$
& Hardware
& Workers \\
\midrule
Phospholipid pore formation & 1000 & 1 & H1 & 8  \\
Phospholipid flip flop & 1000 & 1 & H1 & 8 \\
Cholesterol flip flop & 500 & 3 & H1 & 8\\
Cholesterol desorption & 1000 & 3 & H1 & 8 \\
Membrane permeation AA & 100 & 4 & H2 & 8 \\
Membrane permeation CG & 10 & 4 & H2 & 6 \\
DNA base-rolling & 10, 2000& 1 & H5 & 4\\
DNA denaturation & 250 & 2 & H9 & 4 \\
Protein folding 2F21 & 5000 & 1 & H4 & 8 \\ 
Protein folding 2A3D & 5000 & 1 & H4 & 8 \\
BT Ligand unbinding 2 & 100 & 1 & H6 & 7 \\
BT Ligand unbinding 1 & 100 & 1 & H6 & 7\\
NaCl nucleation & 1000 & 3 & H1 & 8 \\
Cellulose dissolution & 5000 & 1 & H4 & 4 \\
Diels-Alder reaction & 5 & 3 & H8 & 8 \\
Water autoionization & 1 & 1 & H3 & 8\\
Ethene methylation & 2 & 3 & H7  & 8\\
Ethene to ethoxide & 2 & 3 & H7  & 8  \\
Ethoxide to ethene & 2 & 3 & H7 & 8  \\
T4L-benzene unbinding & 10,100 & 3x3 & H4 & 8 \\
\bottomrule
\end{tabular}
\label{tbl:infinitsettings2}
\end{table}

\clearpage
\subsection{Membrane Permeation}
\label{sec:mper}
\noindent
We study the permeation of a ligand through a lipid bilayer.
For both the all-atom (AA) and coarse-grained (CG) permeation systems, the initial membrane-water configurations were generated using the CHARMM-GUI web server \cite{lee2016charmm}, after which the permeant molecule was added to the system in the water phase. Simulations were performed using the GROMACS 2024.4 \cite{abraham_gromacs_2015} engine within the Infinit software package, with periodic boundary conditions (PBCs) applied throughout. The temperature was maintained at 323 K using the velocity-rescale (V-rescale) thermostat \cite{bussi2007canonical}. This temperature is above the gel-to-liquid phase transition temperature of DPPC \cite{tong2019experimental}. The pressure was maintained at 1 bar using the stochastic cell-rescaling (C-rescale) barostat in a semi-isotropic configuration \cite{bernetti2020pressure}.
The order parameter in the AA simulations is defined as the displacement along the $z$-axis between the geometric centers of the membrane $z_\mathrm{memb}$ and the permeant $z_\mathrm{perm}$:
\begin{equation}
\lambda = z_{\mathrm{memb}} - z_{\mathrm{perm}}
\end{equation}
For the CG simulations, the sign of the order parameter was reversed, as the permeant was initially located below the membrane along the $z$-axis. To simulate the complete pathway while avoiding artificial crossings from periodic boundary conditions (PBCs), an additional lower interface
$\lambda_{-1}$ is used, consequently
sampling [0$^{-\prime}$] instead of [0$^{-}$] \cite{ghysels_exact_2021}.
The interface was set to $\lambda_{-1}=-37$ Å and $-34$ Å for the AA and CG simulations, respectively.

We also defined a collective variable $n_\mathrm{wat}$, which counts the number of water atoms that lie within 0.4 nm for AA, or 0.55 nm for CG, for any atom of the ligand. 

The specific simulation parameters used for the AA and CG systems are described below.

\newpage

\subsubsection{All-atom (AA)}

\begin{figure}[htb]
    \centering
    \includegraphics[width=\linewidth]{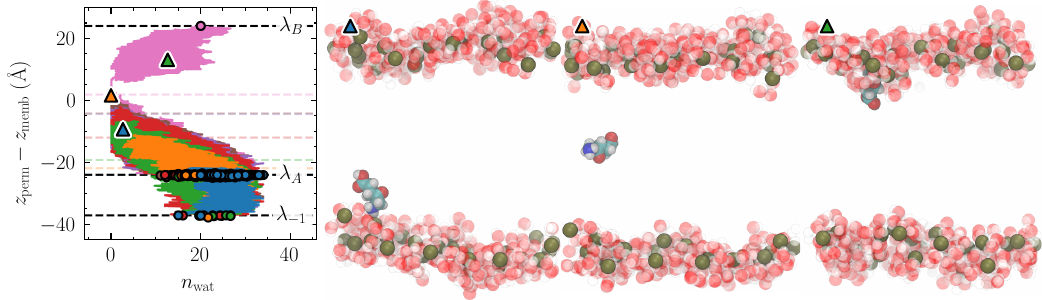}
    \caption{The permeation of a 5-aminolevulinic acid across a 64 DPPC bilayer, which is shown to dehydrate to cross the center of the membrane.
    Only the lipid phosphate atoms and water molecules within and close to the membrane are visualized with the permeant. 
    The plot styling of the 2 CV plot is as described in Fig. 1.}
    \label{fig:perm_aa}
\end{figure}

The AA system consisted of a homogeneous, symmetric bilayer containing 64 DPPC molecules, placed in a tetragonal simulation box of approximately 4.52~nm $\times$ 4.52~nm $\times$ 7.66~nm. The system contained one 5-aminolevulinic acid (5-ALA) molecule, 2671 water molecules, 5 Na$^+$ ions, and 5 Cl$^-$ ions. The CHARMM36 lipid force field and the modified TIP3P water model were used to describe the system \cite{klauda2010update, jorgensen1983comparison}. An integration time step of 2 fs was employed with velocity-Verlet, and all bonds involving hydrogen atoms were constrained using the LINCS algorithm~\cite{hess_lincs_1997}.
Non-bonded interactions were treated using a 1.2 nm cutoff for both Lennard-Jones and Coulomb interactions. For van der Waals interactions, a force-switch modifier was applied between 1.0 and 1.2 nm. The temperature coupling constant for the V-rescale thermostat was set to 2 ps, while the C-rescale barostat was used with a time constant of 5 ps and a compressibility of \(4.5 \times 10^{-5}\) bar\(^{-1}\).

\newpage
\subsubsection{Coarse-grained (CG)}

\begin{figure}[htb]
    \centering
    \includegraphics[width=\linewidth]{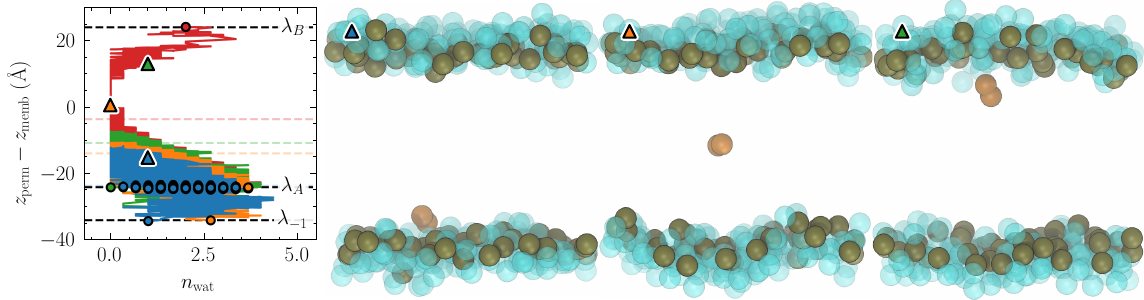}
    \caption{The permeation of a 2-bead P2-P5 permeant across a 100 DPPC bilayer, which is also shown to dehydrate to cross the center of the membrane.
    Only the lipid phosphate atoms and water molecules, in blue, within and close to the membrane are visualized with the permeant. 
    }
    \label{fig:perm_cg}
\end{figure}

The CG system consisted of a homogeneous, symmetric bilayer containing 100 DPPC molecules, placed in a tetragonal simulation box of approximately 5.66~nm $\times$ 5.66~nm $\times$ 9.20~nm. The system contained 1361 water beads, 16 Na$^+$ beads, and 16 Cl$^-$ beads. The Martini~3 force field~\cite{souza2021martini} was used to describe the bead interactions. A single permeant molecule was added to the system and represented by two Martini beads, P2-P5.

Non-bonded interactions were calculated using the Verlet cutoff scheme with a cutoff of 1.1~nm for both Lennard-Jones and Coulomb interactions. Electrostatic interactions were treated using the reaction field method with a relative dielectric constant of \(\epsilon_r = 15\). Van der Waals interactions were truncated at 1.1~nm using a potential-shift modifier. All MD simulations were performed with an integration time step of 20~fs with velocity-Verlet. The temperature coupling constant for the V-rescale thermostat was set to 1~ps, while the C-rescale barostat was used with a time constant of 12~ps and a compressibility of \(3 \times 10^{-4}\)~bar$^{-1}$.

\newpage

\subsection{Pore formation and lipid flip-flop in a 3:1 DMPC:DMPG bilayer}
\begin{figure}[htb]
    \centering
    \includegraphics[width=\linewidth]{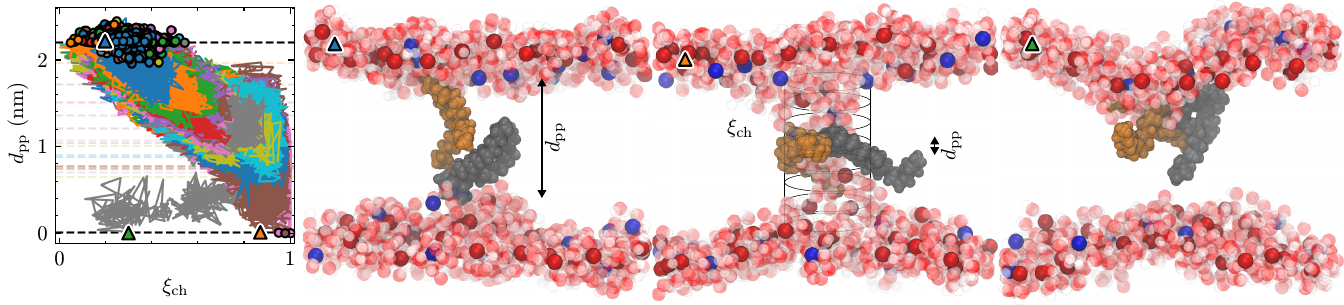}
    \caption{Opening a toroidal pore and observing lipid flip-flop in a 3:1 DMPC:DMPG bilayer using only a simple pair-distance $d_\mathrm{pp}$ in the membrane normal direction, with the polar defect $\xi_\mathrm{ch}$ shown purely as a CV.
    The DMPC and DMPG phosphate atoms are shown in red and blue apart from the two lipids selected by $d_\mathrm{pp}$, which are shown as complete molecules.
    Water close to and within the membrane is also shown.
    After the first opened pore (yellow triangle), a flip-flop trajectory was eventually sampled (green triangle).
    }
    \label{fig:dmpcdmpg}
\end{figure}
\label{sec:pfff}
\noindent
$\infty$RETIS has recently been used to characterize pore formation and lipid flip-flop in a pure DMPC bilayer membrane \cite{zhang_membrane_2026}, yet there is no fundamental barrier to studying more complex membranes, like multi-component bilayers.
Here we apply Infinit to observe pore formation and lipid flip-flop in a symmetric 3:1 DMPC:DMPG bilayer: 96 DMPC and 32 DMPG lipids solvated by 5709 water molecules and neutralized with 32 potassium ions.
The membranes were prepared using the  CHARMM-GUI web server and simulated with GROMACS 2025.1. Lipids were described with CHARMM36 and the modified TIP3P water force field.
The temperature was maintained at 300 K using the V-rescale thermostat, and the pressure was maintained at 1 bar using the C-rescale barostat in a semi-isotropic configuration.
An integration time step of 2 fs was employed with the velocity-Verlet algorithm, and all bonds involving hydrogen atoms were constrained using the LINCS algorithm.
Non-bonded interactions were treated using a 1.2 nm cutoff for both Lennard-Jones and Coulomb interactions.
For van der Waals interactions, a force-switch modifier was applied between 1.0 and 1.2 nm. The temperature coupling constant for the V-rescale thermostat was set to 1 ps while the C-rescale barostat was used with a time constant of 5 ps and a compressibility of \(4.5 \times 10^{-5}\) bar\(^{-1}\).

As a CV, we utilize the chain coordinate $\xi_\mathrm{ch}$ \cite{hub_probing_2017}, which characterizes the formation of a continuous polar defect through a membrane-spanning cylinder, and ranges from $\xi_\mathrm{ch}\approx0.2$ at equilibrium (defect-free) to $\xi_\mathrm{ch}\approx0.8-1.0$ when filled with water, marking a continuous polar defect.
As the order parameter, we utilized $d_\mathrm{pp}$ (as named $d_\mathrm{1}$ in the original study \cite{zhang_membrane_2026}) for the DMPC:DMPG bilayer.
The distance $d_\mathrm{pp}$ is calculated as follows:
\begin{enumerate}
    \item The phosphate atoms are sorted by their $z$ coordinate, and, because
    the total number of lipids is even, split into an upper and lower set \{U\} and \{L\} with 64 lipids each.
    \item The closest phosphate pair in Euclidean distance $(i^*\in \{U\},j^*\in \{L\})$ is identified between
    the two sets.
    \item For this pair, the order parameter is the $z$ distance between their phosphate atoms,
    \begin{equation}
        d_\mathrm{pp} = \left|z_{i^*}-z_{j^*}\right| .
    \end{equation}
\end{enumerate}
Applying Infinit to minimize this distance $d_\mathrm{pp}$, a toroidal pore formed as the two $d_\mathrm{pp}$ lipids met in the center of the membrane, where continued epochs eventually also sampled the flip-flop of a DMPG lipid, which can be interpreted as a pore formation $\rightarrow$ pore closing trajectory \cite{zhang_membrane_2026}; see Fig.~\ref{fig:dmpcdmpg}.

\newpage
\subsection{Cholesterol Flip-Flop and Desorption}
\label{sec:cffe}
\noindent
To study cholesterol flip-flop, we simulated a membrane containing 86 DPPC lipids and 42 cholesterol
molecules, corresponding approximately to a 2:1 DPPC:cholesterol ratio, and
4720 water molecules.
The system was prepared with CHARMM-GUI, where the lipids were described by CHARMM36 and water by the modified TIP3P force field.
Dynamics were run with GROMACS 2025.1 in the NPT ensemble, and utilized the same MD settings as section \ref{sec:pfff}.

To capture cholesterol flip-flop, we define an order parameter that measures the
largest normalized displacement of a cholesterol oxygen atom toward the opposite
leaflet. The coordinate $d_\mathrm{cff}$ is calculated as follows:
\begin{enumerate}
    \item The membrane midplane is defined as the average of the DPPC phosphate atoms $i$, $z_i^P$
    \begin{equation}
        z_{\mathrm{mem}} = \left\langle z_i^{\mathrm P}\right\rangle
    \end{equation}
    \item The average cholesterol oxygen distance from the midplane is
    \begin{equation}
        h_{\mathrm{chol}} =
        \left\langle \left|z_k^{\mathrm O}-z_{\mathrm{mem}}\right|\right\rangle
    \end{equation}
    where $z_k^O$ is the oxygen z coordinate for cholesterol $k$.
    \item Cholesterol oxygens are assigned to their initial upper ($U$) or lower
    ($D$) leaflet based on the initial reference geometry. Their signed normalized displacement is
    \begin{equation}
        \xi_k = -\frac{z_k^{\mathrm O}-z_{\mathrm{mem}}}{h_{\mathrm{chol}}},
        \qquad k\in U,
    \end{equation}
    for oxygens initially in the upper leaflet and
    \begin{equation}
        \xi_k =  \frac{z_k^{\mathrm O}-z_{\mathrm{mem}}}{h_{\mathrm{chol}}},
        \qquad k\in D,
    \end{equation}
    for oxygens initially in the lower leaflet.
    \item The order parameter is the largest normalized displacement,
    \begin{equation}
    	d_\mathrm{cff} = \max_k \xi_k .
    \end{equation}
\end{enumerate}
Negative $d_\mathrm{cff}$ values correspond to cholesterol molecules remaining in their starting
leaflet, whereas positive values indicate motion of a cholesterol oxygen toward the opposite leaflet.

We then considered a vector defined by the selected cholesterol's oxygen and tail carbon atom, and
calculated its relative tilt angle $\theta_\mathrm{chol}$ with the membrane $xy$ plane.
$\theta_\mathrm{chol}$ goes from $0^\circ$ to $180^\circ$ where $90^\circ$ represents parallel to the bilayer $xy$ plane.

To capture cholesterol desorption, we define an order parameter that measures the
largest cholesterol displacement from the membrane midplane. The distance $d_\mathrm{cde}$
is calculated as follows:
\begin{enumerate}
    \item The membrane midplane is defined as the average of the DPPC phosphate atoms in the $z$-direction,
    \begin{equation}
        z_{\mathrm{mem}} = \left\langle z_i^{\mathrm P}\right\rangle .
    \end{equation}
    \item For each cholesterol molecule $c$, we define the mean $z$-coordinate of all its atoms as   $z_c^\mathrm{chol}$.
    \item The order parameter is the largest displacement from the midplane,
    \begin{equation}
    d_\mathrm{cde} = \max_c \left|z_c^{\mathrm{chol}}-z_{\mathrm{mem}}\right| .
    \end{equation}
\end{enumerate}
The coordinate $d_\mathrm{cde}$ thus tracks the cholesterol molecule farthest from the bilayer
center along the membrane normal.

\newpage
\subsection{Water autoionization}
\label{sec:h2o}

\begin{figure}[htb]
\centering
    \includegraphics[width=0.99\linewidth]{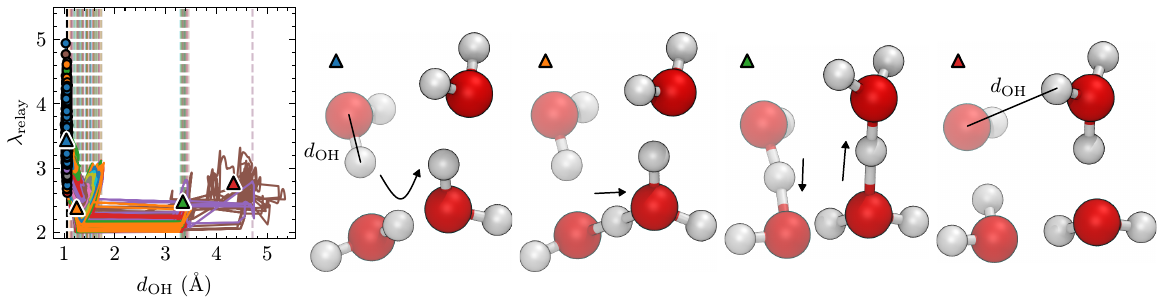}
    \caption{The sampling of water autoionization reactions.
    By only utilizing Infinit with $d_\mathrm{OH}$, primarily only short, vibrational two-water proton transfer trajectories were initially sampled; see the short paths in the $d_\mathrm{OH}<2$ Å region.
    As $d_\mathrm{OH}$ is discontinuous, a jump between 1.0--3.0 Å can be observed when a third water molecule becomes involved, which occurs when $\lambda_\mathrm{relay}\rightarrow2$.}
    \label{fig:infinit_h2o}
\end{figure}

We simulated 32 water molecules with CP2K in a cubic box of side length 0.985284 nm with periodic boundary conditions. The forces were calculated with DFT using the revPBE functional with D3 dispersion correction, DZVP-MOLOPT-SR-GTH basis sets, and GTH pseudopotentials \cite{kuhne_cp2k_2020,perdew_generalized_1996,grimme_consistent_2010,goedecker_separable_1996}.
The dynamics were propagated under constant energy, using a time step of 0.5 fs with velocity-Verlet, where the velocities of the shooting move were drawn from a Maxwell-Boltzmann distribution corresponding to an average temperature of 300 K.

To capture water autodissociation,
we utilize the previously used order parameter $d_\mathrm{OH}$ that tracks either
the longest O-H bond in intact water or the shortest hydronium-hydroxide contact \cite{moqadam_local_2018,zhang_highly_2024},

\begin{enumerate}
    \item Compute all the O-H distances under periodic boundary conditions.
    \item Assign each hydrogen to its nearest oxygen, and count how many hydrogens end up assigned to each oxygen.
	 If every oxygen has the same number of assigned hydrogens, the system is classified as intact water.
	 Otherwise, a dissociated hydronium/hydroxide pair is present.

    \item \emph{Intact-water case.} $d_\mathrm{OH}$ is the largest O and its second-nearest hydrogen distance (its more weakly bound proton).
    \item \emph{Dissociated case.} The oxygen with the most assigned hydrogens is identified as the hydronium oxygen, and the oxygen with the fewest as the hydroxide oxygen.
	 $d_\mathrm{OH}$ is then the minimum distance between the H atoms of hydronium and the O atom of the hydroxide.
\end{enumerate}
As the product state is relatively unstable, we set $\lambda_A=1.050$ Å and $\lambda_B$ to be a very large number not to be reached, and thus only sample $A{\rightarrow}A$ paths.

We calculate a second CV $\lambda_\mathrm{relay}$ that quantifies local proton-wire character:

\begin{enumerate}
	\item We name the hydrogen selected by $d_\mathrm{OH}$ as H$^A$.
	\item Given the two smallest O-H bond distances for H$^A$, we define a ratio $r_A$ that always calculates the longer $d_\mathrm{L, OH^A}$ bond divided by the shorter $d_\mathrm{S, OH^A}$ bond,
	\begin{equation}
		r_A=\frac{d_\mathrm{L, OH^A}}{d_\mathrm{S, OH^A}}
	\end{equation}
      This ratio $r_A$ is thus always at least 1, and approaches 1 when the proton H$^A$ sits exactly between the two oxygen atoms.
      \item We then find the smallest analogous ratio for a neighboring atom H$^B$ whose O--H$^B$--O pair shares one oxygen with the active O--H$^A$--O pair,
      \begin{equation}
		r_B=\frac{d_\mathrm{L, OH^B}}{d_\mathrm{S, OH^B}}
      \end{equation}
      \item $\lambda_\mathrm{relay}$ can then be defined as
      \begin{equation}
	     \lambda_\mathrm{relay}=r_A + r_B
      \end{equation}
\end{enumerate}
A $\lambda_\mathrm{relay}$ value close to 2 therefore indicates a proton relay involving 3 oxygen atoms.

\newpage
\subsection{Protein folding}
\label{sec:protein-folding}

\begin{figure}[htb]
    \centering
    \includegraphics[width=\linewidth]{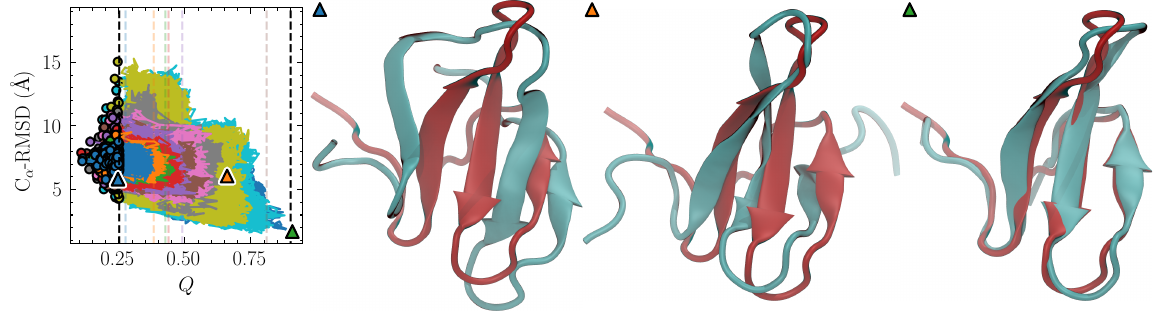}
    \caption{A 2D representation of the Infinit simulations for protein 2F21, where we project all observed paths on the protein C$_\alpha$-RMSD relative to the folded state and the fraction of native contacts, $Q$. 
    }
    \label{fig:2a3d}
\end{figure}

The sequences of the two proteins representative of the 2F21 and 2A3D entries are GSKLPPGWEKRMSRDGRVYYFNHITGTTQFERPSG and MGSWAEFKQRLAAIKTRLQALGGSEAELAAFEKEIAAFESELQAYKGKGNPEVEALRKEAAAIRDELQAYRHN. These sequences were taken from the supporting information of \citenum{lindorff-larsen_how_2011}.

The sequences were input to the AlphaFold \cite{jumper2021highly} server to obtain a topology, which was used in CHARMM-GUI to parameterize the proteins using the CHARMM36m force field. The two proteins were then solvated, and counterions were added to neutralize the charge. 2F21: 52 \AA{} side length, 4200 TIP3P waters, 3 chloride ions; 2A3D: $\sim$~64 \AA{} side length, $\sim$~8000 TIP3P waters, 1 sodium ion. We then exported the solvated systems to GROMACS format using the input generator provided on CHARMM-GUI. We ran the MD using GROMACS 2026.2, using a velocity-Verlet integrator and a 2 fs timestep.
We initially simulated the two systems at 700 K to unfold the proteins, then performed NVT and NPT equilibration at 360 K for protein 2F21 and 370 K for protein 2A3D; we used the final frame of the NPT simulations as input for the Infinit simulations.

We ran the Infinit simulations in the NVT ensemble at 360 K for 2F21 and 370 K for 2A3D, with the V-rescale thermostat and its temperature coupling constant set to 1 ps.
We used the fraction of native contacts, $Q$, as the order parameter. We define a native contact as a pair of non-hydrogen atoms, separated by at least 3 residues, that are within 4.5 \AA{} in the AlphaFolded structure. We then extract the distance between native contact pairs in the AlphaFolded structure, denoted $r_{0,i}$. For each of these contact pairs, we compute
\begin{equation}
    Q_i=\frac{1}{1+e^{-a(r_i-r_{0,i}b)}},
\end{equation}
where $a=5$ \AA{} and $b=1.8$, and $r_i$ is the instantaneous distance between the two atoms forming a contact pair. The final order parameter is then given as the average over all contacts
\begin{equation}
    Q = \sum_{i=0}^{N}Q_i/N.
\end{equation}

We also monitor the C$\alpha$-RMSD to the AlphaFolded structure during all simulations.
We do not simulate the $[0^-]$ ensemble to save computational cost.

\newpage

\subsection{DNA base-rolling}
\label{sec:dna}
\begin{figure}[htb]
    \centering
    \includegraphics[width=0.5\linewidth]{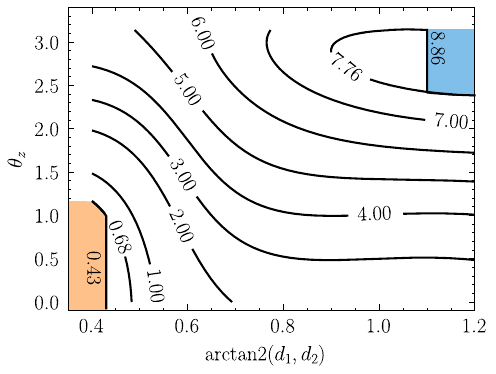}
    \caption{Contour lines of the order parameter for the DNA simulations, where the orange region corresponds to state $A$ ($\lambda<0.43$), and the blue region corresponds to state $B$ ($\lambda>8.86$).}
    \label{fig:op-contour-lines-dna}
\end{figure}

We investigate the Watson-Crick-Franklin (WCF) to Hoogsteen (HG) transition for the sequence 5'-CGCATACGC-3'. The initial geometries were generated with MDNA \cite{van2026mdna}, and parameterized using the amber-OL21 force field \cite{zgarbova2021z}. We solvated the system in a box with side length $ \sim$47 \AA {} containing 3055 TIP3P waters, 22 potassium ions, and 6 chloride ions to achieve charge neutrality and an ionic strength of 0.1 M.
We performed the Infinit simulations using OpenMM~\cite{eastman2024openmm} at 300 K in the NVT ensemble. We used a VVVRIntegrator, as implemented with \textit{openmmtools}~\cite{sivak2014time}, using a friction coefficient of 1.0 ps$^{-1}$ and a timestep of 2 fs.

Because the first couple of ensembles had very short paths, we used an adaptive subcycle: we calculated the order parameter every 10 MD steps if the trajectory length was less than 2000 timesteps. If an MD trajectory exceeded 2000 timesteps, the subcycle changed to 2000 MD steps. A more suitable alternative, denoted multi-resolution wire-fencing, has now been implemented~\cite{michler2026multi}.

We performed an initial simulation using the $\lambda=\text{arctan2}(d_1,d_2)$ order parameter, with the two distances given in Figure~\ref{MS:fig:protein_dna} of the main text. These did produce "reactive" paths, but the configurations classified as state $B$ using this order parameter did not actually belong to an HG configuration, but rather to WCF-like configurations where the base pair did not roll completely, but rather shifted in such a way that the distances $d_1$ and $d_2$ corresponded with the HG configurations. Such configurations were also found in \citenum{vreede_atomistic_2019} (see figure 2D in that reference).

Based on these simulations, we constructed a second order parameter that also accounted for the angle between the normal vectors of the two 6-rings in each of the two base pairs, such that state $B$ corresponds to a configuration where a pair was rotated 180$^{\circ}$.  However, this order parameter eventually led to the thymine beginning to tilt and roll, and not the adenine. 

We therefore devised a third order parameter that included the angle between the normal vector of the 6-ring in adenine and the vector between two ends of one of the DNA strands (oxygen atoms O5' and O3' on strand A). The order parameter in this case was $\lambda(d_1,d_2,\theta_z) = \arctan2(d_1,d_2)  + \theta_z$, but it was later realized that $\theta_z$ should be less important at the beginning and more important during the final parts of the transition.

The final order parameter was therefore a small feed-forward neural network with  $2\rightarrow3\rightarrow3\rightarrow 1$ architecture using a $\tanh$ activation function, where the inputs are given by $\textbf{x} = (\arctan2(d_1,d_2), \theta_z)$. The neural network was fit to hand-drawn contour lines, resulting in the following weights:
\begin{align}
\mathbf{h}^{(1)} &= \tanh\left(\begin{pmatrix}-1.386235 & 0.500958\\ 1.154050 & 0.313874\\ 3.981060 & -0.425482\end{pmatrix}\mathbf{x} + \begin{pmatrix}-0.137976\\ -1.556311\\ -1.566792\end{pmatrix}\right), \\
\mathbf{h}^{(2)} &= \tanh\left(\begin{pmatrix}-0.960172 & -2.038644 & -0.590478\\ -1.379555 & -3.058921 & -0.043933\\ 3.646883 & 0.406786 & 2.714619\end{pmatrix}\mathbf{h}^{(1)} + \begin{pmatrix}1.017014\\ 2.058933\\ 0.585410\end{pmatrix}\right), \\
y &= \begin{pmatrix}-2.960908 & 3.041072 & 2.504452\end{pmatrix}\mathbf{h}^{(2)} + \begin{pmatrix}2.699680\end{pmatrix}.
\end{align}

To ensure that the stable state bounds corresponded to previous simulations, the final form of the order parameter was
\begin{equation}
    \lambda =
    \begin{cases}
        \arctan2(d_1,d_2), & \text{if } \arctan2(d_1,d_2) \leq 0.43 \text{ and }y(\textbf{x}) \leq0.68, \\
        \arctan2(d_1,d_2)+7.76, & \text{if } y(\textbf{x})\geq7.76, \\
        y(\textbf{x}) & \text{otherwise}. \\
    \end{cases}
\end{equation}%
where $y(\textbf{x})$ corresponds to the neural-network output.
We use a maximum path length of 40 ns, where paths are rejected if they become longer than this. The contours of the order parameter and the stable states are visually illustrated in Figure~\ref{fig:op-contour-lines-dna}.

\newpage

\subsection{Denaturation of coarse-grained DNA}
\label{sec:cg-dna-denaturation}
A coarse-grained DNA 12-base-pair duplex with sequence $5'\text{-TATCTGGCTTGT-}3'$ has been generated using Open3SPN.2 \cite{lu2021openawsem} to study denaturation. Each of the 24 nucleotides is modeled by three beads, representing the phosphate backbone ($\mathrm{P}$), the sugar ring ($\mathrm{S}$), and the base ($\mathrm{B}$). Interactions between beads are described by 3SPN.2 \cite{hinckley2013experimentally}. The structure is placed in a periodic cubic box of dimensions $(15\times 15 \times 15)$ nm, corresponding to ~3.6 mg/mL duplex concentration.
The solvent is implicitly modeled with an ion concentration of 100 mM. Electrostatic interactions are treated by Debye-Hückel with a 5 nm cut-off. All simulations were performed in OpenMM in the NVT ensemble at 293 K.
The equations of motion are integrated by a Langevin integrator with Velocity Verlet discretization \cite{sivak2014time}, using a 20 fs timestep and a friction coefficient of $3$ ps$^{-1}$. The friction coefficient has been chosen to match free translational diffusion with \textit{polarized dynamic light scattering} (DLS) experiments of duplexes of equal sequence length measured at similar temperature, salt- and duplex concentration \cite{eimer1991rotational}.
The system has been energy-minimized and equilibrated for 1 $\mathrm{\mu s}$. The last frame of the equilibrium trajectory serves as an initial configuration for the denatured system by displacing one strand by half a box length and reassigning the velocities.
The equilibrium run of the denatured system is carried out by using the same parameters as for the equilibrium run of the bound system. Based on these equilibrium runs, the order parameter $\lambda$ was derived. 

We defined $\lambda$ to capture the transition from a fully formed duplex, state $A$, to completely denatured DNA, state $B$,

\begin{equation}
    \label{eq:dna-denat-rc}
    \lambda = \sum_{i = 1}^{N/2} s(\|\mathbf{r}^\mathrm{B}_i-\mathbf{r}^\mathrm{B}_{N-i+1}\|) + 
  \begin{cases}
  1, & d_\text{min} \le d_\text{hyb},\\[4pt]
  \dfrac{d_\text{denat} - d_\text{min}}{d_\text{denat} - d_\text{hyb}}, & d_\text{hyb} < d_\text{min} <
  d_\text{denat},\\[4pt]
  0, & d_\text{min} \ge d_\text{denat},
  \end{cases}.
\end{equation}
The first term of the reaction coordinate measures the number of formed native base pairs by summing over bases $i$ in strand 1, $B_1=\{1,\dots,N/2\}$, and taking the distance to its native Watson-Crick-Franklin paired base $j$ in the anti-parallel strand with base indices $B_2=\{1+N/2,\dots,N\}$.
The first term is sensitive to register shifts, end-fraying, and bubble formation, and equals the total number of base pairs, $N/2=12$, if all bases are hybridized with their native counterpart. The switching function
\begin{equation}
    s(x) = \begin{cases} 
    \frac{1}{1+\big(\frac{x-d_0}{r_0}\big)^6} & \text{if} \quad x > d_0, \\
    1 & \text{if} \quad x \leq d_0,
    \end{cases}
\end{equation}
indicates a formed native base pair by evaluating to unity if the distance between bases $\| \mathbf{r}_i^\mathrm{B} - \mathbf{r}^\mathrm{B}_{N-i+1}\| \leq d_0 = 5.6$ Å, the upper distance between two paired bases. The width of the switching function is set by $r_0 = 1.5$ Å. The second term in Equation \ref{eq:dna-denat-rc} involves a linearly decreasing function of the minimum distance between a bead $m$ from strand $S_1$ and a bead $n$ from strand $S_2$, with positions $\mathbf{r}_m$, and $\mathbf{r}_n$, respectively,
\begin{equation}
    d_\mathrm{min} = \min_{m\in S_1, n \in S_2}(\| \mathbf{r}_m - \mathbf{r}_n \|).
\end{equation}
The piecewise function in the second term equals unity if the shortest inter-particle distance across the two strands is smaller than $d_\mathrm{hyb}=8$ Å, and zero if larger than $d_\mathrm{denat} = 12$ Å.

Infinit was set up with OpenMM, relying on the velocity Verlet velocity randomization integrator \cite{sivak2014time}. The initial configuration of the DNA duplex used in the Infinit procedure proposed in this work is picked from the last frame of the equilibrium simulation. The maximum allowed path length was 100 ns.

\newpage

\newpage
\subsection{Trypsin-benzamidine unbinding}
\label{sec:trypben}
\begin{figure}[htb]
    \centering
    \includegraphics[width=0.7\linewidth]{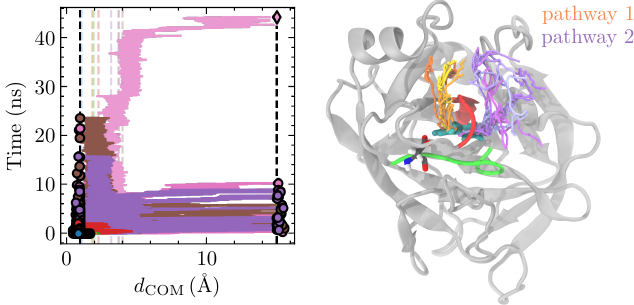}
    \caption{Complementary views of the Infinit unbinding simulation of
    Fig.~\ref{MS:fig:protein_dna}d in the form of sampled Infinit paths projected onto $d_\mathrm{COM}$
    and MD time, and a three-dimensional rendering of the
    trypsin--benzamidine complex with sampled unbinding trajectories
    visualized (COM benzamidine). The benzamidinium center of geometry is traced for
    representative paths of pathway~1 (orange) and pathway~2 (purple). The protein
    is shown as a cartoon with the S1 pocket residues defining $d_\mathrm{COM}$ and the Asp189 anchor highlighted.
    }
    \label{fig:unbinding_SI}
\end{figure}

The trypsin--benzamidine unbinding process was studied using the crystal structure of bovine $\beta$-trypsin in complex with benzamidine (PDB ID 3PTB) from CHARMM-GUI. For the trypsin protein (220 residues)
the CHARMM36m force field was used and for benzamidine CGenFF version~\texttt{3.0} (as integrated in CHARMM-GUI) was used~\cite{vanommeslaeghe2010, vanommeslaeghe_automation_2012}. The ligand was modeled as the benzamidinium cation (net charge $+1$), consistent with its solution p$K_\mathrm{a}$ of $\approx 11.6$~\cite{lam2003structure}. Titratable residues were assigned the protonation states corresponding to pH~7.7, matching the experimental conditions of Ref.~\cite{guillain1970use}: Asp and Glu deprotonated, Lys and Arg protonated, and all three histidines neutral, with the catalytic His57 in the $\delta$-tautomer so that N$\varepsilon$2 can accept the Ser195 hydroxyl proton. All six native disulfide bridges (Cys22--Cys157, Cys42--Cys58, Cys128--Cys232, Cys136--Cys201, Cys168--Cys182, Cys191--Cys220) and the structural Ca$^{2+}$ ion in the 70--80 calcium-binding loop were retained. The complex was solvated with 10{,}175 TIP3P water 
molecules~\cite{jorgensen1983comparison} in a cubic box of edge 6.91~nm and neutralized with nine Cl$^-$ ions, yielding 33{,}749 atoms.

All simulations were performed with GROMACS 2024.4. Following steepest-descent minimization and the standard CHARMM-GUI equilibration protocol, an unbiased equilibrium MD trajectory of 10~ns was propagated in the NPT ensemble at 298.15~K and 1~bar using a velocity-Verlet integrator and a 2~fs timestep, with bonds to hydrogen constrained by LINCS and water geometry by SETTLE~\cite{miyamoto_settle_1992}.
The temperature was maintained with the V-rescale thermostat with its coupling constant set to 1 ps and the pressure with the C-rescale using a time constant of 5 ps and a compressibility of $4.5 \times 10^{-5}$~bar$^{-1}$.
The final frame of the trajectory was taken as the starting configuration for all production runs reported here.
The complex is intact in the starting configuration,
with the benzamidinium carbon 0.385~nm from Asp189~C$\gamma$ and a bidentate salt bridge in which each amidinium nitrogen donates a hydrogen bond to a distinct carboxylate oxygen (N$\cdots$O distances of 0.284 and 0.266~nm).

The \texttt{max\_length} parameter was set to $10^5$ phase points (20~ns) for resource efficiency up until the first reactive path was found, after which it was increased to $2.5\times10^5$ phase points (50~ns).
Two pathways were observed during sampling,
also visualized in~\ref{fig:unbinding_SI}. After 8 epochs, including 2,500 MC moves in total, one event following pathway 1 and 41 events following pathway 2 were found. The Infinit run was terminated after both pathways were sampled.

The order parameter $d_\mathrm{COM}$ used is the distance between the COM of the C$\alpha$ atoms of the eleven residues lining the S1 specificity pocket (Ser190, Cys191, Gln192, Ser195, Val213, Trp215, Gly216, Gly219, Cys220, Lys224 and Tyr228) and the COM of the benzamidinium molecule. In the equilibrated bound complex $d_\mathrm{COM} \approx 1.1$~\AA{}, i.e.\ the ligand sits essentially at the center of the pocket; the bound state $A$ was therefore defined by $d_\mathrm{COM} < 1.0$~\AA{} and the unbound state $B$ by $d_\mathrm{COM} > 15.0$~\AA{}.

The pathway-discriminating coordinate $x_\mathrm{pocket}$ is constructed in a protein-internal frame anchored at the S1 pocket. Taking $\mathbf{r}_0 = $ Asp189~C$_\alpha$ as origin, the unit vectors 
\begin{equation}
\mathbf{e}_x = \frac{\mathbf{r}_{191} - \mathbf{r}_0}{|\mathbf{r}_{191} - \mathbf{r}_0|}, \qquad
\mathbf{e}_z = \frac{\mathbf{e}_x \times (\mathbf{r}_{221} - \mathbf{r}_0)}{|\mathbf{e}_x \times (\mathbf{r}_{221} - \mathbf{r}_0)|}, \qquad
\mathbf{e}_y = \mathbf{e}_z \times \mathbf{e}_x
\end{equation}
define a right-handed orthonormal basis, where $\mathbf{r}_{191}$ and
$\mathbf{r}_{221}$ are the C$\alpha$ positions of Cys191 and Gln221 and
$\mathbf{e}_z$ is normal to the plane they span with the origin. With
$\mathbf{r}_\mathrm{lig}$ the geometric centre of benzamidinium,
\begin{equation}
x_\mathrm{pocket} = (\mathbf{r}_\mathrm{lig} - \mathbf{r}_0) \cdot \mathbf{e}_x .
\end{equation}
The basis is rebuilt from the instantaneous C$\alpha$ positions at every
evaluation, so $x_\mathrm{pocket}$ is invariant to global rotation and
translation of the complex and reports on the direction in which the ligand
leaves the pocket. The orthogonal projections onto $\mathbf{e}_y$ and
$\mathbf{e}_z$ were recorded but not used for classification.

\newpage
\subsection{T4 lysozyme L99A--benzene unbinding}
\label{sec:t4l_benzene}
\begin{figure}[h]
    \centering
    \includegraphics[width=0.8\linewidth]{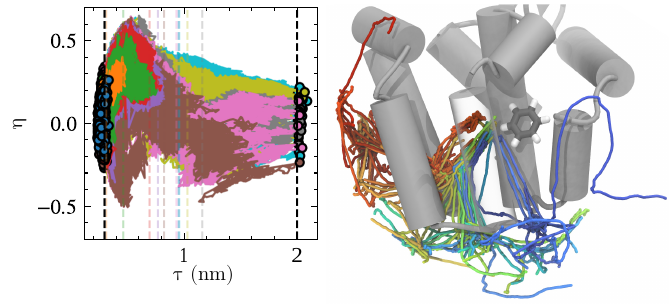}
    \caption{T4 lysozyme L99A -- benzene unbinding using Infinit with a distance-based order parameter $\tau$, with the sampled paths also projected onto the channel coordinate $\eta$.
    54 sampled $A{\rightarrow}B$ Benzene unbinding pathways from T4 lysozyme L99A were sampled, and are shown with the 3D visualization of the protein, where one helix is made transparent for visual purposes. The strings illustrate smoothed unbinding trajectories, colored by their $\eta$ value after their first crossing at $\tau=1.2$ nm, where low $\eta$ corresponds to blue and high $\eta$ corresponds to red, and intermediate values correspond to colors in between.}
    \label{fig:t4l}
\end{figure}
\noindent
The unbinding of benzene from the L99A mutant of T4 lysozyme (T4L) was studied using the crystal structure of the benzene-bound complex (PDB ID 1L84). The simulation files were obtained from PLUMED-NEST (plumID:23.030), following the system preparation described by Capelli et al.~\cite{capelli2019}. The protein was described using the AMBER14SB force field, benzene using the General AMBER Force Field (GAFF), and water using the TIP3P model.

Following 2,000 steps of minimization, the system was equilibrated for 2~ns in the NVT ensemble and 5~ns in the NPT ensemble, followed by an additional 50~ns MD equilibration simulation. The temperature was maintained at 300~K using the V-rescale thermostat, while pressure was controlled at 1~bar during NPT equilibration using the Parrinello--Rahman barostat. The Infinit simulations employed GROMACS 2026.2 with a 2~fs integration timestep in the NVT ensemble.

The CV utilized for the order parameter was defined as the average minimum distance between benzene and five residues surrounding the internal binding cavity: Ile78, Tyr88, Met102, Val111, and Leu121:
\begin{equation}
\tau =
\frac{1}{|\mathcal{R}|}
\sum_{R \in \mathcal{R}}
d_{\min}(\mathrm{benzene},R),
\end{equation}
where $\mathcal{R}$ denotes the set of selected residues, $|\mathcal{R}|$ is the number of residues in the set, and $d_{\min}$ is the minimum distance between any of the atoms in the ligand and any of the atoms in the residue. The bound and unbound states were defined by $\lambda_A=0.3$~nm and $\lambda_B=2.0$~nm, respectively.
The results reported in the main text were obtained using the new multi-resolution wire-fencing (MRWF) move~\cite{michler2026multi} instead of the standard WF move \cite{zhang_enhanced_2023}, with a high-resolution subcycle of 10 and a low-resolution subcycle of 100 subcycles; we used 3 subsets and 3 subtrajectories (see Ref.~\citenum{michler2026multi} for more details).

For visualization of the unbinding pathways, an additional coordinate $\eta$ was defined as the normalized difference in average minimum distances to two groups of binding residues:
\begin{equation}
\begin{aligned}
    \eta &=
    \frac{{\Delta}_1-{\Delta}_2}
         {{\Delta}_1+ {\Delta}_2}, \\[6pt]
    {\Delta}_i &=
    \frac{1}{\lvert\mathcal{R}_i\rvert}
    \sum\limits_{R\in\mathcal{R}_i}
    d_{\min}(\mathrm{benzene},R).
\end{aligned}
\end{equation}
where $\mathcal{R}_1={\mathrm{Ile78},\mathrm{Tyr88}}$ and $\mathcal{R}_2={\mathrm{Met102},\mathrm{Val111},\mathrm{Leu121}}$. Positive and negative values of $\eta$ indicate relatively greater ligand proximity to the second and first residue groups, respectively. This coordinate was used exclusively for pathway visualization.

As the first $A{\rightarrow}B$ path was sampled quickly (0.2 days, see Table \ref{MS:tbl:infinitstats}), we continued sampling to qualitatively observe its decorrelation.
The sampled reactive trajectories in Fig.~\ref{fig:t4l}b reveal distinct pathways for benzene unbinding from the internal cavity of T4 lysozyme L99A, corresponding 
to the DG (colored blue in Fig.~\ref{fig:t4l}b) and HJ (red) egress routes in ref.~\citenum{nunes2021ligand}.
The 2D plot shows that route DG was sampled first (brown line in Fig.~\ref{fig:t4l}a), after which the other route eventually became sampled.
The total simulation time was 3.6 $\mu s$, requiring 1.9 days of wall time and yielded 54 unbinding trajectories.

\newpage
\subsection{Diels-Alder}
\label{sec:diels-alder}
\begin{figure}[h]
\centering
    \includegraphics[width=0.6\linewidth]{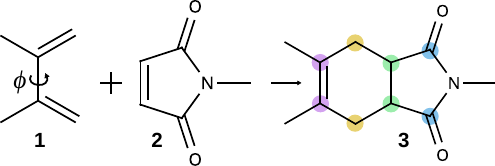}
    \caption{The Diels-Alder reaction studied, where the angle $\phi$ that determines the cis/trans product is shown. We also highlight the atoms used for the center-of-mass dihedral angle $\theta_{\text{com}}$, which is calculated as the angle between the COM of the purple - yellow - green - blue pairs.}
\label{fig:diels-alder}
\end{figure}

We investigated the Diels-Alder reaction illustrated in Figure~\ref{fig:diels-alder}, where the diene \textbf{1} and dienophile \textbf{2} molecules are treated with the semi-empirical DFTB3 method~\cite{gaus2011dftb3} with the 3OB parameter set~\cite{gaus2013parametrization}, and solvated in 565 TIP3P water molecules, using a periodic cell with side lengths of 25.95 \AA{}.

\noindent

All molecular dynamics simulations were set up using AmberTools25 and performed using the Sander software~\cite{case2023ambertools}. We used a 2 fs time step for all simulations, with all bonds to hydrogen constrained (including those in the QM region). We maintained the temperature at 300~K using Langevin dynamics with a collision frequency of 1 ps$^{-1}$.

In the path sampling simulations, we used the negative average of two distances as the order parameter: \(-d_{1,2} = -\frac{(d_1 + d_2)}{2}\). The first distance, \(d_1\), is defined as the minimum distance between the bond-forming carbon atoms of the diene and the bond-forming carbon atoms of the dienophile. After identifying the atoms that define \(d_1\), we calculated \(d_2\), which represents the minimum distance between the two remaining bond-forming carbon atoms: one from the diene and one from the dienophile (see the illustration in Figure~\ref{MS:fig:ai_combo}a in the main text).
In the first set of simulations, which yielded the product most similar to the initial configuration, we updated the interfaces every 280 MC moves per Infinit epoch. In the second set of simulations, where this dependence on the initial configurations vanished, we updated the interfaces every 1,000 MC moves per epoch.

In addition to the order parameter, we track whether the product is in the endo/exo state using the dihedral angle, $\theta_\text{com}$, formed between 4 center-of-masses, each consisting of 2 atoms, which are illustrated in Figure~\ref{fig:diels-alder}. To distinguish between the cis/trans products, we also tracked the dihedral angle $\phi$ between the two CH$_3$-groups of the diene along the single bond.

Restraints were necessary due to excessively long paths observed in the $[0^-]$ ensemble when the reactants diffused far apart. To prevent this behavior, a restraint potential \( U(r) \) is activated when the center-of-mass distance between the reacting molecules, \( d_{\text{C}} \), exceeds 4 \AA{}. The restraint potential is defined as follows:

\begin{equation}
    U(r) =
    \begin{cases}
        0 & \text{if } d_{\text{C}} \leq a_0, \\
        \frac{1}{2}k(d_{\text{C}}-a_0)^2 & \text{if } a_0 < d_{\text{C}} \leq a_1, \\
        k(a_1-a_0)d_{\text{C}} & \text{if } a_1 < d_{\text{C}}.
    \end{cases}
\end{equation}
In this equation, \( k = 10 \) kcal/(mol·Å\(^2\)), \( a_0 = 4 \) \AA{} and \( a_1=5 \) \AA{}.

\newpage
\subsection{NaCl Crystal Nucleation}
\label{sec:nacl}

We studied NaCl nucleation by simulating 760 ion pairs solvated in 3519 water molecules, modeled using the alkali halide force field developed by Joung and Cheatham with SPC/E water \cite{joung_determination_2008,berendsen_missing_1987} at 298.15 K and 1 bar in the NPT ensemble with the velocity-rescale thermostat and C-rescale barostat; a similar setup to the one described by \citenum{hantal_nucleation_2026}.
Using GROMACS 2025.1, an integration time step of 2 fs was employed with velocity-Verlet.
Non-bonded interactions were treated using a 0.9 nm cutoff.
The temperature coupling constant for the V-rescale thermostat was set to 2.5 ps, while the isotropic C-rescale barostat was used with a time constant of 5 ps and a compressibility of \(4.5 \times 10^{-5}\) bar\(^{-1}\).

The main CV, the size of the largest crystalline cluster, $N_\mathrm{SLCC}$, is as described in previous studies \cite{hantal_nucleation_2026, jiang_forward_2018} and was calculated with the help of the Pyscal Python package \cite{menon_pyscal_2019}.
For each ion, its coordination number $n_i$ is the number of ions that lie within a radius of 4.0 Å.
Similarly, its neighbor-averaged Steinhardt bond-order parameter $\bar{q}_4(i)$ is evaluated over the same 4 Å shell.
An ion is classified as crystalline if both $n_i\geq4$ and $\bar{q}_4(i)>0.35$, with $N_\mathrm{SLCC}$ being the largest cluster containing crystalline ions within 3.5 Å of one another.

For $N_\mathrm{attach}$, we consider non-crystalline ions that are coordinated with any of the crystalline ions in the selected $N_\mathrm{SLCC}$ cluster, $n_i^\mathrm{cl}$, such that
\begin{equation}
    N_\mathrm{attach} = \sum_{i\notin\mathrm{SLCC}}w_i^\mathrm{coord}w_i^\mathrm{q_4}
\end{equation}
with
\begin{equation}
    w_i^\mathrm{coord}=\min(\frac{n^\mathrm{cl}_i}{4},1)
\end{equation}
\begin{equation}
    w_i^\mathrm{q_4}=\min(\frac{\bar{q}_4}{0.35},1)
\end{equation}
The utilized Infinit parameter thus becomes $\lambda=N_\mathrm{SLCC} + N_\mathrm{attach}$.

\newpage
\subsection{Cellulose dissolution}
\label{sec:cellulose}
\noindent
We studied the dissolution of cellulose in the ionic
liquid 1-ethyl-3-methylimidazolium acetate
([EMIM][OAc]). A crystalline cellulose I$\beta$
structure was generated using the Cellulose-builder
toolkit~\cite{gomes2012}, from which a bundle of
seven cellulose chains, each with a degree of
polymerisation of eight, was extracted.
The bundle was solvated with 1700 EMIM cations
and 1700 acetate anions using GROMACS 2026.2, yielding
a system of 45\,397 atoms in a cubic box of
approximately 7.81 nm side length.

The system was prepared and equilibrated using GROMACS 
2023.3~\cite{abraham_gromacs_2015}. Following energy 
minimisation, short restrained NVE and NVT simulations 
were performed, followed by NPT equilibration at 350 K and 
1 atm. The cellulose position restraints were 
progressively relaxed before a 500 ns unrestrained NPT 
simulation. The integration time step was initially 0.5 fs 
and subsequently increased to 2 fs. 
The Infinit simulations were initiated in the NVT ensemble using GROMACS 2026.2.

Interactions were described using the all-atom OPLS-AA 
force field, with ionic-liquid parameters from 
Sambasivarao and Acevedo and Doherty et 
al.~\cite{sambasivarao2009,doherty2017}. The ionic-liquid 
partial charges were uniformly scaled by a factor of 0.8. 
Periodic boundary conditions were applied in all three 
dimensions, and the Infinit simulations employed a 2 fs 
integration time step with the velocity-Verlet integrator. 
Bonds involving hydrogen were constrained using LINCS. 
Lennard-Jones and real-space Coulomb interactions used a 
1.0 nm cutoff, with the potential-shift-Verlet modifier 
applied to Lennard-Jones interactions. Long-range 
electrostatics were treated using PME, with analytical 
dispersion corrections applied to energy and pressure. The 
temperature was maintained at 350 K using the V-rescale 
thermostat with a coupling constant of 0.5 ps, without 
pressure coupling.

To characterise cellulose dissolution, we used
the mean solvent-accessible surface area (SASA)
per cellulose atom as the order parameter,
calculated using the Shrake--Rupley algorithm
implemented in MDTraj~\cite{McGibbon2015MDTraj}:
\begin{equation}
    \lambda_{\mathrm{SASA}} =
    \frac{1}{N_{\mathrm{cell}}}
    \sum_{i=1}^{N_{\mathrm{cell}}} A_i,
\end{equation}
where $A_i$ is the accessible surface area of
cellulose atom $i$ and $N_{\mathrm{cell}}$ is
the total number of cellulose atoms.
Only cellulose atoms were included in the SASA calculation, with increasing values indicating greater exposure of the cellulose surface.

To further characterise the structural changes associated with dissolution, we quantified the asymmetric opening of the cellulose fibril using an additional structural descriptor representing the mean change in local interchain separation at the opening end. Initially neighbouring cellulose chains were identified from a common reference configuration corresponding to the initial configuration of the Infinit simulation. For each neighbouring chain pair, transverse distances between corresponding glucopyranose ring centres were calculated by projecting their separation vectors onto the plane perpendicular to the reference fibril axis. Changes in these distances relative to the reference configuration were averaged over all initially neighbouring chain pairs and the two terminal glucose positions at the opening end. The resulting descriptor provides a continuous measure of local fibril opening, with positive values indicating increased mean interchain separation relative to the reference structure.

\newpage
\subsection{Zeolite-catalyzed ethene methylation and surface ethoxide formation}
\label{sec:mlp}

\begin{figure}[htb]
\centering
    \includegraphics[width=0.8\linewidth]{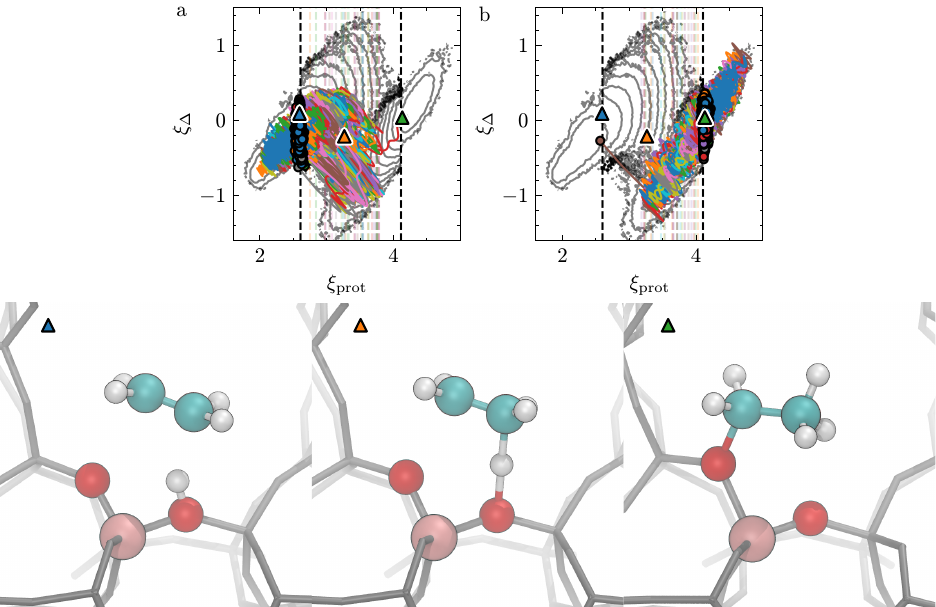}
    \caption{(a) The formation of ethoxide from ethene and (b) its reverse reaction.
    The 2D cv plots reveal a hidden degree of freedom as overlapping regions between the (a) and (b) plots yield either 100\% $A{\rightarrow}A$ paths or 100\% $B{\rightarrow}B$ paths. Carbon, oxygen, hydrogen and silicon are colored as turquoise, red, white and pink, and the rest of the zeolite is illustrated as grey bonds, where the three geometries were generated from the forward reaction.
    The 2D CV styling is as described in
    Fig.\ref{MS:fig:combo}f-g, where the grey contour curves represent the free energy landscape as calculated from converged $\infty$RETIS simulations \cite{bocus_dynamically_2026}.
    }
\label{fig:zeolite_fb}
\end{figure}
\noindent
We consider three chemical reactions in the H-ZSM-5 zeolite previously studied with $\infty$RETIS \cite{bocus_dynamically_2026}, and refer to that for the full computational details: the methylation of ethene by methanol (623~K) (Fig~\ref{MS:fig:ai_combo}b), the protonation of ethene to yield a surface ethoxide species (573~K), and its reverse reaction (Fig~\ref{fig:zeolite_fb}a, b).
All simulations were driven by a system-specific MACE machine learning potential (MLP) \cite{batatia_mace_2022,batatia_design_2025} trained on PBE-D3(BJ) \cite{perdew_generalized_1996, grimme_effect_2011, grimme_consistent_2010, goedecker_separable_1996} data.
The MD was run using the Atomic Simulation Environment software package \cite{hjorth_larsen_atomic_2017}, with a timestep of 0.5 fs in the NVT ensemble, where the temperature was controlled by Langevin dynamics using a time constant of 100 fs. Hereafter, we briefly describe the utilized order parameters.

\begin{figure}[h]
\centering
    \includegraphics[width=0.7\linewidth]{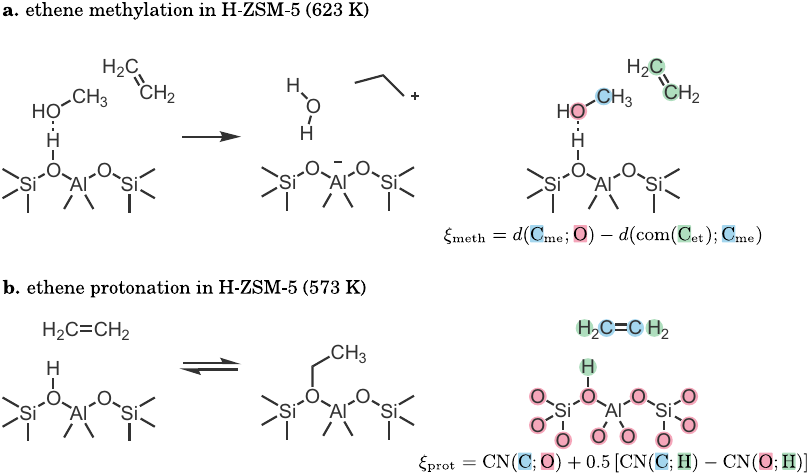}
    \caption{A schematic depiction of the ethene methylation by methanol (a) and the ethene conversion to a surface ethoxide species (b), together with the order parameters that have been used in the Infinit simulations.}
\label{fig:zeolite_ops}
\end{figure}

For the methylation reaction, the order parameter is set to $\xi_\mathrm{meth} = d(\mathrm{C_{me}};\mathrm{O}) - d(\mathrm{com}(\mathrm{C_{et}});\mathrm{C_{me}})$, and can be interpreted to increase with an increased methanol C--O distance and a decrease in the distance between ethene center of mass and the methanol carbon
(Figure \ref{fig:zeolite_ops}a).

For the protonation, $\xi_\mathrm{prot} = \mathrm{CN}(\mathrm{C};\mathrm{O}) + 0.5\,[\mathrm{CN}(\mathrm{C};\mathrm{H}) - \mathrm{CN}(\mathrm{O};\mathrm{H})]$ is a linear combination of coordination numbers, where C denotes the ethene carbon atoms, O denotes all framework oxygen atoms, and H denotes all the hydrogen atoms (including the Br\o{}nsted acid site, see Figure \ref{fig:zeolite_ops}b).
$\mathrm{CN}(A;B)$ is a smooth coordination number between two atom groups $A$ and $B$,
\begin{equation}
\mathrm{CN}(A;B) = \sum_{i \in A}\sum_{j \in B} \frac{1-(d_{ij}/d_0)^{6}}{1-(d_{ij}/d_0)^{12}} 
\end{equation}
with $d_{ij}$ the distance between atoms $i \in A$ and $j \in B$. $d_0$ was set to 1.5 \AA~if $A$ or $B$ are the hydrogen atoms, and 2.2 \AA~otherwise.

$\xi_\mathrm{prot}$ can be interpreted to increase with C-O bond formation ($\mathrm{CN}(\mathrm{C};\mathrm{O})$) and a O-H to C-H proton transfer ($0.5\,[\mathrm{CN}(\mathrm{C};\mathrm{H}) - \mathrm{CN}(\mathrm{O};\mathrm{H})]$).
We thus also consider the difference between bond formation and proton transfer, 
$\xi_\mathrm{\Delta}=\mathrm{CN}(\mathrm{C};\mathrm{O})-0.5\,[\mathrm{CN}(\mathrm{C};\mathrm{H}) - \mathrm{CN}(\mathrm{O};\mathrm{H})]$, describing whether bond formation is ahead of or behind the proton transfer.

The deprotonation reaction uses the same order parameter $\xi_\mathrm{prot}$ (with reversed sign).

\noindent

\newpage

\bibliography{references2}